\documentclass[12pt,a4paper]{iopart}

\usepackage[english]{babel}
\usepackage[latin1]{inputenc}
\usepackage[T1]{fontenc}
\usepackage{graphicx}

\usepackage{iopams}

\usepackage{color}

\usepackage[colorlinks,citecolor=blue,linkcolor=blue,urlcolor=black]{hyperref}

\newcommand{\eq}[1]{(\ref{#1})}

\newcommand{\bB}{{\mathbf{B}}}
\newcommand{\bun}{\hat{\mathbf{b}}}
\newcommand{\vpar}{{v_{||}}}
\newcommand{\bv}{{\mathbf{v}}}

\newcommand{\dd}{{\rm d}}

\begin{document}

\title[Low-collisionality radial neoclassical transport in piecewise omnigenous stellarators]{Low-collisionality radial neoclassical transport in piecewise omnigenous stellarators}

\author{Iv\'an Calvo$^1$, Jos\'e Luis Velasco$^1$ and F\'elix I. Parra$^{2}$}

\vspace{0.2cm}

\address{$^1$Laboratorio Nacional de Fusi\'on, CIEMAT, 28040 Madrid, Spain}
\address{$^2$Princeton Plasma Physics Laboratory, Princeton, NJ 08543, USA}


\vskip 0.5cm

{\large
\begin{center}
\today
\end{center}
}


\begin{abstract}
The recent concept of piecewise omnigenity has broadened the space of known stellarator magnetic fields with optimized radial neoclassical transport, i.e. the space of fields that do not lead to a $1/\nu$ regime in the low-collisionality radial neoclassical fluxes. At low collisionality, neoclassical transport in piecewise omnigenous stellarators is analogous to the banana regime of tokamaks and omnigenous stellarators. In this paper, radial neoclassical transport in this regime is calculated analytically for model piecewise omnigenous fields. For the radial energy flux, geometric quantities are identified that can strongly affect the size of banana transport, and therefore should be taken into account when designing actual magnetic configurations based on piecewise omnigenity. The accuracy of these analytical results is confirmed by comparing them to numerical simulations. The radial particle flux and the ambipolarity condition are also calculated, and an analytical solution for the radial electric field is given, which coincides with the result for non-quasisymmetric omnigenous fields.
\end{abstract}

\section{Introduction}
\label{sec:introduction}

Stellarator magnetic fields~\cite{Helander2014} do not, in general, confine collisionless particles. Whereas in axisymmetric toroidal magnetic fields the radial component of the magnetic drift velocity averages to zero over all particle orbits, in generic three-dimensional fields the orbit-averaged radial magnetic drift is non-zero for particles trapped in certain regions of the flux surfaces. At low collisionality, this causes large radial neoclassical fluxes that scale with the inverse of the collision frequency: the so-called $1/\nu$ regime~\cite{Kovrizhnykh1984, Calvo_2017}. Large $1/\nu$ transport can be prevented by a careful design of the stellarator magnetic field known as stellarator optimization. Wendelstein 7-X is the first large stellarator designed from first-principles optimization and has demonstrated experimentally that neoclassical optimization works~\cite{Beidler2021}. However, further optimization beyond Wendelstein 7-X is needed to achieve confinement levels that are enough for a reactor~\cite{Beurskens_2021, Carralero2022, Bozhenkov2026, Velasco2021b}. Over the last few years, second-generation optimized configurations that are potential reactor candidates  have been obtained computationally~\cite{Sanchez2023, Sanchez2026, Goodman2024, Goodman2025, Hegna2025, Lion2025, Swanson_2026, Lazerson_2026_arXiv}. The optimization of Wendelstein 7-X and these second-generation optimized configurations relies on the theoretical concept of omnigenity~\cite{Cary1997, Parra2015}. In omnigenous fields\footnote{Quasisymmetric and tokamak magnetic fields can be viewed as particular cases of omnigenous fields.}, the sought-for property that all trapped particles have zero orbit-averaged radial drift is attained by making the second adiabatic invariant constant on each flux surface. This imposes topological constraints on the contours of constant magnetic-field strength, which must close either toroidally, poloidally or helically. Omnigenous fields with poloidally closed magnetic-field strength contours, called quasi-isodynamic, possess the important property of giving zero bootstrap current at low collisionality~\cite{Helander2009}, enabling the use of an island divertor, the most mature exhaust solution for stellarators. Quasi-isodynamicity is the guiding principle in the design of Wendelstein 7-X~\cite{Grieger_fst_1992} and many of the new-generation configurations.

Recently, the concept of piecewise omnigenity has been introduced~\cite{Velasco2024, Velasco2025}, expanding the space of stellarator magnetic fields that are optimized for radial neoclassical transport; i.e. the space of fields in which the orbit-averaged radial drift vanishes for all particles and, therefore, give zero $1/\nu$ neoclassical transport. In piecewise omnigenous fields, the second adiabatic invariant is only piecewisely constant on each flux surface (it can be discontinuous at junctures between different trapping wells), but, still, the orbit-average of the radial drift is zero for all particles. These fields are not subject to the aforementioned topological constraints, which opens a new avenue for the generation of optimized configurations and the design of hopefully simpler stellarator reactors. This novel theoretical concept has attracted considerable attention and is already proving fruitful. Analytical results have demonstrated the existence of piecewise omnigenous magnetic fields with zero bootstrap current~\cite{Calvo2025}, overturning the long-standing belief that quasi-isodynamic configurations are the only magnetic fields in which radial and parallel neoclassical transport can be optimized simultaneously. Numerical optimization has shown that piecewise omnigenous configurations satisfying magnetohydrodynamic equilibria can be obtained and that piecewise omnigeneity is potentially relevant for the design of candidate reactor configurations~\cite{Fernandez-Pacheco2026, Liu_arXiv, Liu2026}. Finally, the combination of piecewise omnigenity with quasi-isodynamicity or quasi-axisymmetry, explored in \cite{Velasco2026, Velasco_arXivb}, looks promising for the design of more compact stellarator configurations that are compatible with an island divertor.

Like in omnigenous fields (see \cite{Landreman2012, Helander2009}), the low-collisionality radial neoclassical fluxes in piecewise omnigenous fields exhibit a banana regime, in which the fluxes are proportional to the collisionality. This is a consequence of the vanishing of the orbit-averaged radial drift for all trajectories. In order to predict the absolute level of radial neoclassical transport, one needs to carry out the complete banana regime calculation. This is the subject of the present paper. We will show that the size of the banana transport can strongly vary within the family of piecewise omnigenous fields, and will identify the geometric features that determine this size, which needs to be controlled when optimizing using piecewise omnigeneity as a guiding principle.

The rest of the paper is organized as follows. In section \ref{sec:ion_DKE} we introduce the drift-kinetic equation that we will employ to calculate the ion radial neoclassical fluxes at low collisionality. In section \ref{sec:Q_banana_regime} we calculate analytically the ion energy flux in the banana regime of a model piecewise omnigenous field and identify the main geometric properties that determine the size of the transport in this regime. We also give the analytical expression for the ion particle flux and, by imposing ambipolarity, we solve for the radial electric field in terms of the ion density and ion temperature gradients. These analytical results, derived for exactly piecewise omnigenous fields, are compared to neoclassical simulations in approximately piecewise omnigenous fields in section \ref{sec:numerical simulations}. In section \ref{sec:conclusions} we summarize the conclusions of the paper.


\section{Drift-kinetic equation}
\label{sec:ion_DKE}

We consider a strongly magnetized plasma consisting of ions and electrons confined in a stellarator magnetic field $\bB$ with nested flux surfaces. We assume that the electrons are adiabatic. Strong magnetization means that $\rho_* = \rho/a \ll 1$, where $\rho_*$ is the normalized ion gyroradius, $a$ is the stellarator minor radius, $\rho = v_{\rm th}/\Omega$ is the ion gyroradius, $v_{\rm th} = \sqrt{2T / m}$ is the ion thermal speed, $T$ is the ion temperature, $m$ is the ion mass, $\Omega = Ze B / m$ is the ion gyrofrequency, $Ze$ is the ion charge, $e$ is the proton charge and $B = |\bB|$ is the magnetic field strength.

Neoclassical transport calculations in low collisionality fusion plasmas require a kinetic treatment. The smallness of the normalized ion gyroradius, $\rho_* \ll 1$, allows the rigorous elimination of the gyromotion (i.e. the fast gyration of strongly magnetized charged particles around magnetic field lines) and the derivation of a reduced kinetic equation called the drift-kinetic equation~\cite{Hazeltine_1973}. In order to write the ion drift-kinetic equation, we introduce phase-space coordinates. As spatial coordinates we employ $\{r, \theta, \zeta\}$, where $r$ is a radial coordinate labeling flux surfaces, and $\theta$ and $\zeta$ are, respectively, poloidal and toroidal Boozer angles~\cite{Boozer1981}. In these coordinates, the magnetic field can be written in two different ways,
\begin{equation}
\bB = \Psi'_t \nabla r \times \left( \nabla\theta - \iota \nabla\zeta \right)
\end{equation}
and
\begin{equation}\label{eq:Boozer_covariant}
\bB = I_t \nabla\theta + I_p  \nabla\zeta + \eta \nabla r,
\end{equation}
where $2\pi \Psi_t(r)$ is the toroidal flux, $\iota(r)$ is the rotational transform, $I_t(r)$ and $I_p(r)$ are proportional to the toroidal and poloidal currents, respectively, and primes denote derivatives with respect to $r$. Since we will only deal with gyrophase-invariant functions, we can use $\{v,\lambda, \sigma\}$ as coordinates in this reduced velocity space. Here, $v = |\bv|$ is the magnitude of the velocity,
$\lambda = (v^2 - \vpar^2)/v^2 B$ is the pitch-angle coordinate, $\vpar = \bv\cdot\bun$ is the component of the velocity parallel to the magnetic field, $\bun = B^{-1}\bB$ is the unit vector along the magnetic field and $\sigma = \vpar/|\vpar|$ is the sign of $\vpar$, which, in terms of the independent coordinates, reads
\begin{equation}
\vpar(r,\theta,\zeta,v,\lambda,\sigma) = \sigma v \sqrt{1 - \lambda B(r,\theta,\zeta)} \, .
\end{equation}
From this expression, we can easily distinguish between two types of particles, passing and trapped, depending on the nature of their orbits. Passing particles are those for which $v_{||}$ never vanishes and are characterized by $ 0 \le \lambda < B_M^{-1}(r)$, where $B_M(r)$ is the maximum  of $B(r,\theta,\zeta)$ on the flux surface $r$. Trapped particles bounce back and forth between two points at which $v_{||}$ vanishes, and are defined by $B_M^{-1}(r) \le \lambda \le B_m^{-1}(r)$, where $B_m(r)$ is the minimum  of $B(r,\theta,\zeta)$ on the flux surface $r$.

In coordinates $\{r,\theta,\zeta, v,\lambda,\sigma\}$, the drift-kinetic equation reads
\begin{equation}\label{eq:DKE_general}
v_{||}\bun\cdot\nabla h + \bv_{M}\cdot\nabla r \, \Upsilon f_{M} = C_{ii}[h].
\end{equation}
Here, $h(r, \theta,\zeta,v,\lambda,\sigma)$ is the non-adiabatic component of the deviation of the distribution function from a Maxwellian
\begin{equation}
f_{M} (r,v) = n\left(\frac{m}{2\pi T}\right)^{3/2}\exp\left(- \frac{m v^2}{2T}\right),
\end{equation}
$n(r)$ and $T(r)$ are the ion density and temperature,
\begin{equation}
\Upsilon = \frac{n'}{n} + \frac{T'}{T} - \frac{Ze E_r}{T} + \frac{T'}{T}\left(\frac{mv^2}{2T} - \frac{5}{2}\right),
\end{equation}
$E_r(r)$ is the radial electric field,
\begin{equation}
\bv_{M}\cdot\nabla r = \frac{v_{||}}{B} (\bB\times\nabla r)\cdot \nabla\left(\frac{v_{||}}{\Omega}\right)
\end{equation}
is the radial magnetic drift and $C_{ii}$ is the linearized ion-ion collision operator. In the drift-kinetic equation \eq{eq:DKE_general}, we have neglected the ion-electron collision term because it is smaller than ion-ion collision term by a factor $\sqrt{m_e/m} \ll 1$, where $m_e$ is the electron mass. In what follows, we will use the model collision operator
\begin{equation}\label{eq:model_collision_operator}
C_{ii}[h] = \nu_{ii} \left({\cal L}[h] + \frac{m u \vpar }{T} f_M\right),
\end{equation}
where the first term corresponds to pitch-angle scattering and the second term ensures momentum conservation. Here,
\begin{eqnarray}\label{eq:pitch-angle-scatt_large_aspect_ratio}
{\cal L}[h]  = 
\frac{ 2 v_{||}}{v^2 B}\partial_\lambda\left(
 v_{||} \lambda \partial_\lambda h
\right)
\end{eqnarray}
is the Lorentz operator,
\begin{equation}\label{eq:def_nuii}
\nu_{ii} (r,v) = 
 \frac{n Z^4 e^4 \ln\Lambda}{4 \pi \varepsilon_0^2 m^2 v_{\rm th}^3}
 \,
\frac{{\rm erf}\left(v/v_{\rm th} \right) - \phi\left(  v/v_{\rm th}   \right)}{\left(v/v_{\rm th}\right)^3}
\end{equation}
is the pitch-angle scattering collision frequency, $\ln\Lambda$ is the Coulomb logarithm, $\varepsilon_0$ is the vacuum permittivity,
\begin{equation}
{\rm erf}(x) = \frac{2}{\sqrt{\pi}} \int_0^x e^{-y^2}\dd y
\end{equation}
is the error function,
\begin{equation}
\phi(x) = \frac{{\rm erf}(x) - (2x/\sqrt{\pi})\exp(-x^2)
}{2 x^2}
\end{equation}
and $u(r, \theta, \zeta)$ is determined by imposing momentum conservation,
\begin{equation}\label{eq:momentum_conservation}
\int \nu_{ii} v_{||} \left({\cal L}[h] + \frac{m u \vpar }{T} f_M\right) \dd^3v = 0.
\end{equation}
Note that, in coordinates $\{v, \lambda, \sigma\}$, velocity space integrals of gyrophase-invariant functions take the form
\begin{equation}\label{eq:Jacobian_velocity_space}
\int \dd^3v \, (\cdot) = \sum_\sigma \int_0^\infty  \dd v \int_0^{B^{-1}}  \dd\lambda \, \frac{\pi B v^3}{|v_{||}|} \, (\cdot).
\end{equation}

In this paper, we  calculate radial neoclassical transport in two low-collisionality regimes: the banana regime in piecewise omnigenous fields (in section \ref{sec:Q_banana_regime}) and the $1/\nu$ regime in non-optimized fields (in \ref{sec:1overnu_general}). One can show that, in these collisionality regimes, \eq{eq:DKE_general} with the model collision operator \eq{eq:model_collision_operator} is correct for large aspect ratio configurations, $R/a \gg 1$, with $R$ the stellarator major radius~\cite{Rosenbluth1972, Herbemont_2022}.

\section{Radial fluxes in the banana regime of piecewise omnigenous fields}
\label{sec:Q_banana_regime}

This section is devoted to the analytical treatment of banana transport in piecewise omnigenous fields. In subsection \ref{sec:solution_DKE_banana_regime} we solve the drift-kinetic equation. In subsection \ref{sec:expression_for_Q_banana_regime} we use this solution to derive an explicit expression for the radial energy flux. In subsection \ref{sec:Gamma_banana_regime} we give an expression for the radial particle flux and the radial electric field.

\subsection{Solution to the drift-kinetic equation in the banana regime}
\label{sec:solution_DKE_banana_regime}

Neoclassically optimized magnetic fields can be equivalently defined as:
\begin{itemize}
\item[--] magnetic fields in which the orbit-averaged radial magnetic drift vanishes for all particles;
\item[--] magnetic fields that give zero $1/\nu$ transport.
\end{itemize}
For omnigenous fields, the connection between these two definitions is well known (see, for example, \cite{Calvo_2017}). As for piecewise omnigenous fields, the explicit proof that all particles have vanishing orbit-averaged radial magnetic drift appeared in \cite{Calvo2025}. In \ref{sec:1overnu_general} of the present paper we show in detail that piecewise omnigenous fields give zero $1/\nu$ transport by first evaluating the $1/\nu$ heat flux for a general stellarator and then showing that it vanishes for piecewise omnigeneous configurations.

Let us consider a neoclassically optimized magnetic field. Since all particles have vanishing orbit-averaged radial magnetic drift, there must exist a function $F(r, \theta,\zeta,v,\lambda,\sigma)$ such that
\begin{equation}\label{eq:def_Fs}
v_{||}\bun\cdot \nabla F
=
-
\bv_{M}\cdot\nabla r \, \Upsilon f_{M}.
\end{equation}
This follows from the fact that the orbit average is defined as the averaging operation that annihilates the operator $v_{||} \bun\cdot \nabla$. Using \eq{eq:def_Fs} and taking
\begin{equation}\label{eq:def_g}
g : = h - F,
\end{equation}
the drift-kinetic equation \eq{eq:DKE_general} can be written as
\begin{equation}\label{eq:DKE_banana}
v_{||}\bun\cdot\nabla g =  C_{ii}[g + F].
\end{equation}

Let $\nu_*$ be the collisionality,
\begin{equation}
\nu_* := \nu_{ii} R/\iota v,
\end{equation}
assume $\nu_* \ll 1$, the condition that defines the banana regime, and expand  \eq{eq:DKE_banana} in small collisionality. One can show (see e.g. \cite{Calvo2025}) that, to lowest order in this expansion, $g$ is odd in $\sigma$ and constant along orbits. For trapped particles, this implies $g \equiv 0$. For passing particles, assuming that the flux surface is ergodic, $g \equiv g(r,v,\lambda,\sigma)$. The function $g(r,v,\lambda,\sigma)$ is found from the equation
\begin{eqnarray}\label{eq:eq_for_g0_passing}
&&\left\langle
\frac{B}{|v_{||}|} C_{ii}[g + F] 
\right\rangle =
0, \quad \mbox{ for $0 \le \lambda < B_M^{-1}$,}
\end{eqnarray}
where $\langle\cdot\rangle$ denotes flux surface average~\cite{Helander2014}.

The reasoning leading to \eq{eq:eq_for_g0_passing} is valid for any neoclassically optimized magnetic field, including  the set omnigenous stellarator fields (and therefore particularly relevant subsets of omnigenous fields such as axisymmetric, quasisymmetric or quasi-isodynamic fields) and the set of piecewise omnigenous fields.

\begin{figure}
\centering
\includegraphics[width=0.65\linewidth]{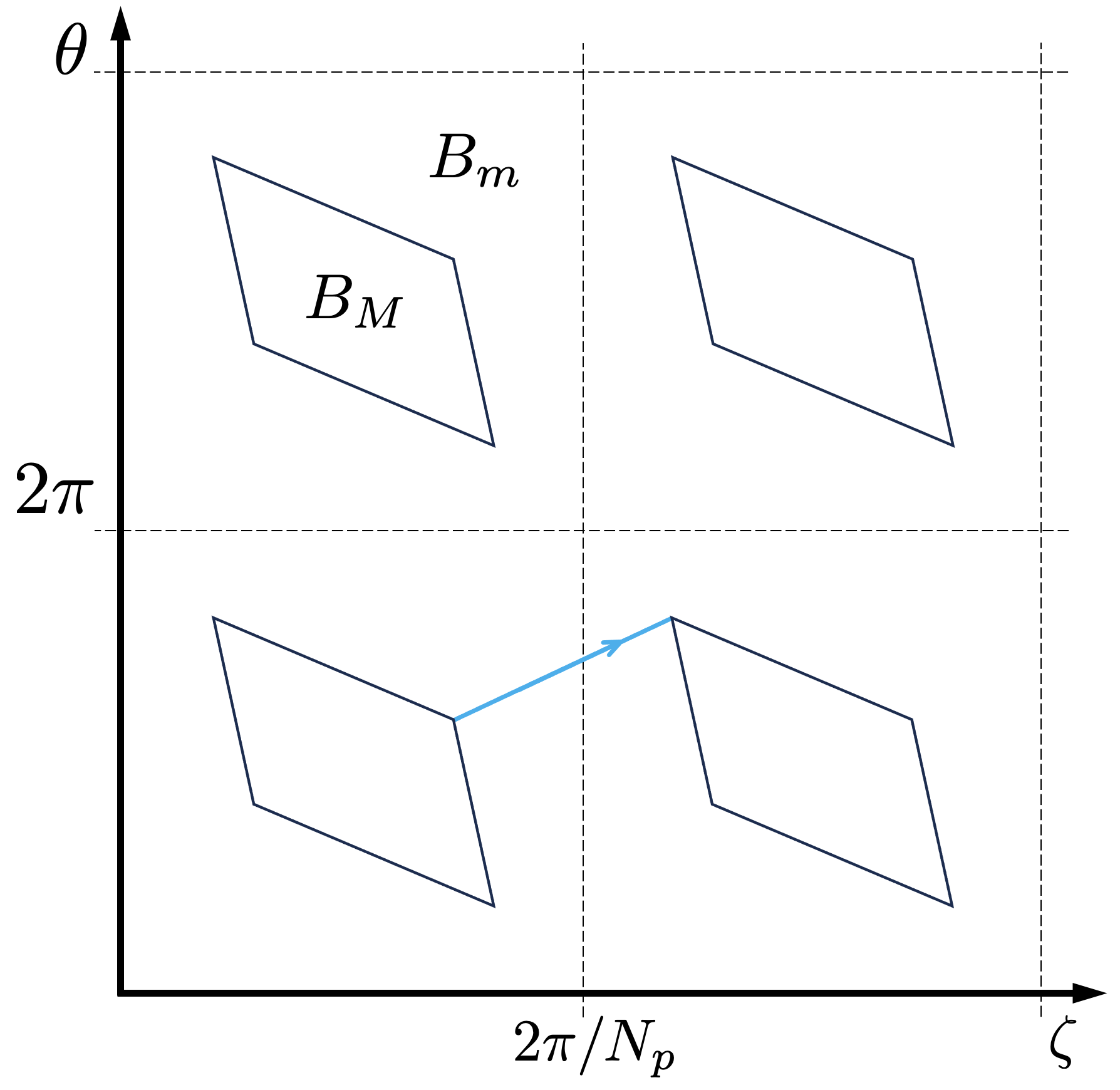}
\caption{Sketch of $B$ on a flux surface for a prototypical piecewise omnigenous field. The blue line is a segment of a field line and $N_p$ is the number of field periods.}
\label{fig:prototypical_pwO_field}
\end{figure}

In what follows, we focus on piecewise omnigenous fields and, in order to make analytical progress, on what we call prototypical piecewise omnigenous fields, which have the form shown in figure \ref{fig:prototypical_pwO_field}. These paradigmatic examples of piecewise omnigenous fields were introduced in the original reference \cite{Velasco2024}. In these fields, $B$ takes two values, $B_M$ inside the parallelograms and $B_m$ outside, and $\iota$ is such that corners of different parallelograms are joined as indicated in the figure. One can find stellarator configurations satisfying magnetohydrodynamic equilibrium that are approximations to a prototypical piecewise omnigenous field on each flux surface~\cite{Fernandez-Pacheco2026}.

\begin{figure}
  \centering
  \includegraphics[width=0.65\linewidth]
  {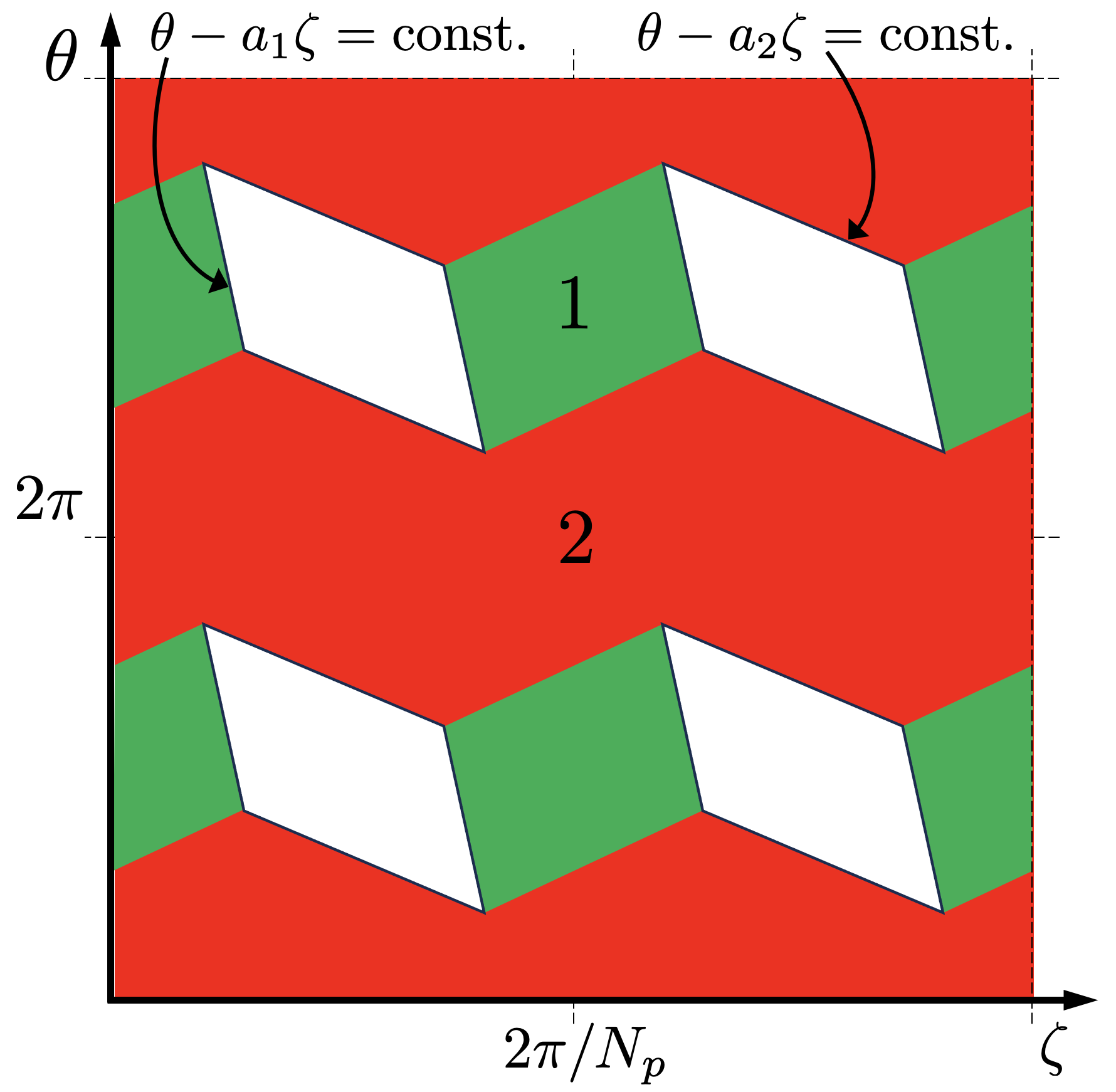}
  \caption{Definition of region 1 (green) and region 2 (red) for the prototypical piecewise omnigenous field of figure \ref{fig:prototypical_pwO_field}.}
  \label{fig:regions_1_and_2}
\end{figure}

We proceed to give an expression for $F$ in a prototypical piecewise omnigenous field (see \ref{sec:calculation_F} for its  derivation). We divide the part of the flux surface that is outside the parallelograms into two pieces, which we call region 1 and region 2, as illustrated in figure \ref{fig:regions_1_and_2}, and say that a side of a parallelogram is of type $i$ if it belongs to the boundary of region $i$, with $i = 1, 2$. We parameterize the sides of the parallelograms as $\theta - a_i \zeta = \mbox{const.}$, where $a_i$ is the slope of sides of type $i$. Then\footnote{For trapped particles, the expression for $F$ given in equation \eq{eq:F_pwO} differs from the one given in reference \cite{Calvo2025}. We discuss this further in \ref{sec:calculation_F}.},
\begin{equation}\label{eq:F_pwO}
\fl
\hspace{1cm}
F =
 \left(
 \frac{v_{||}}{\Omega}\Big\vert_M H(B_M^{-1} - \lambda) - \frac{v_{||}}{\Omega}\Big\vert_m
 \right)
  \frac{I_t \Upsilon}{\Psi'_t} f_{M}
  \sum_{i} k_i \chi_i
  , \quad \mbox{$0 \le \lambda \le B_m^{-1}$}.
\end{equation}
where $H(\cdot)$ is the Heaviside step function,
\begin{equation}\label{eq:del_k_i}
k_i = \frac{a_i + I_p(r)/I_t(r)}{\iota(r) -a_i},
\end{equation}
$\chi_i(r,\theta,\zeta)$ is a function that takes the value 1 in region $i$ and zero otherwise, and $(\cdot)\vert_M$ and $(\cdot)\vert_m$ stand for evaluation of $(\cdot)$ at $B = B_M$ and $B = B_m$, respectively. Note that \eq{eq:F_pwO} implies that $F = 0$ at points where $B = B_M$. Note also that, at $\lambda = B_M^{-1}$, $F$ is continuous but $\partial_\lambda F$ has a jump.

Let us solve equation \eq{eq:eq_for_g0_passing} with the collision operator \eq{eq:model_collision_operator} for the piecewise omnigenous field of figure \ref{fig:prototypical_pwO_field}. Equation  \eq{eq:eq_for_g0_passing}, which is defined for $0 \le \lambda < B_M^{-1}$, reads
\begin{eqnarray}\label{eq:equation_for_g_pwO}
&&
\partial_\lambda
\left\langle
 |v_{||}| \lambda \partial_\lambda (g+F)
\right\rangle
+ \sigma \left\langle u B \right\rangle \frac{m v^2}{2T}  f_M
 =
0,
\end{eqnarray}
where $F$ is given by \eq{eq:F_pwO}. Using that $F$ is non-zero only at points where $v_{||} = v_{||}\vert_m$ and that
\begin{equation}\label{eq:partial_lambda_FSA_F}
\partial_\lambda\left\langle F \right\rangle = \frac{m}{Ze} \frac{v^2}{2} \frac{1}{v_{||}\vert_m}
 G 
\Upsilon f_{M}, \quad \mbox{$0 \le \lambda < B_M^{-1}$},
\end{equation}
with
\begin{equation}\label{eq:def_G}
 G(r,\lambda)  =     \left(
    1 - \frac{\sqrt{1 - \lambda B_m}}{\sqrt{1 - \lambda B_M}}
 \right)
  \frac{I_t}{\Psi'_t}
  \sum_i k_i   \left\langle \chi_i \right\rangle,
\end{equation}
we can integrate \eq{eq:equation_for_g_pwO} in $\lambda$ and obtain, for $0 \le \lambda < B_M^{-1}$,
\begin{eqnarray}\label{eq:equation_for_g_pwO_2}
&&
  \partial_\lambda g
=
-
\frac{\sigma m v }{2\left\langle
 \sqrt{1-\lambda B}
 \right\rangle}
\left(
 \frac{G \Upsilon}{Ze}
+  \frac{\left\langle u B \right\rangle}{T}
\right)
f_{M}
,
\end{eqnarray}
where
\begin{equation}\label{eq:FSA_vpar}
\left\langle
 \sqrt{1 - \lambda B}
 \right\rangle
 =  \sqrt{1 - \lambda B_m} \, \sum_i \left\langle\chi_i\right\rangle + \sqrt{1 - \lambda B_M} \, \left(1 - \sum_i \left\langle\chi_i\right\rangle \right).
\end{equation}
Recalling that $g$ vanishes for trapped particles and integrating \eq{eq:equation_for_g_pwO_2} with the condition $g(\lambda = B_M^{-1}) = 0$ to ensure continuity of $g$ at the boundary between passing and trapped particles, we have
\begin{equation}\label{eq:solution_for_g}
\fl
g(r,v,\lambda,\sigma)
=
H(B_M^{-1} - \lambda)
\left[
\frac{\sigma m v}{2}
\int_\lambda^{B_M^{-1}}
\frac{1}{\left\langle
 \sqrt{1-\lambda B}
 \right\rangle}
\left(
 \frac{G \Upsilon}{Ze}
+  \frac{\left\langle u B \right\rangle}{T}
\right)
\dd\lambda
\right]
f_{M}.
\end{equation}
It remains to calculate $u$, which is determined by imposing the momentum conservation condition \eq{eq:momentum_conservation}.

Using self-adjointness of ${\cal L}$ and the fact that ${\cal L}[\vpar] = - \vpar $, condition \eq{eq:momentum_conservation} reads
\begin{equation}\label{eq:momentum_conservation_pwO}
- \int \nu_{ii}  v_{||} g \dd^3v
- \int \nu_{ii}  v_{||} F \dd^3v
+
n u \{\nu_{ii}\}
 = 0,
\end{equation}
where we have defined the operation
\begin{equation}\label{def:operation_v}
\{ (\cdot) \} = \frac{1}{n}\int (\cdot)  \frac{m v^2}{3T} f_M \dd^3v = \frac{4\pi}{n}\int_0^\infty (\cdot) \frac{m v^4}{3 T} f_M \dd v.
\end{equation}
In the second equality of \eq{def:operation_v}, we have used that, in what follows, we will apply this operation to functions that only depend on $v$. Before solving \eq{eq:momentum_conservation_pwO} for $u$, we need to work out the first two terms of the equation by using the expressions derived above for $g$ and $F$.

The first term in \eq{eq:momentum_conservation_pwO} can be expressed as
\begin{eqnarray}\label{eq:momentum_conservation_pwO_aux}
&&\hspace{-0.5cm}
- \int \nu_{ii}  v_{||} g \dd^3v = \sum_\sigma \sigma\pi B \int_0^\infty \dd v v^3 \nu_{ii} \int_0^{B_M^{-1}} \dd\lambda \,\lambda \partial_\lambda g = 
\nonumber\\[5pt]
&&
-
 \frac{n T B}{Ze \langle B^2\rangle}
 {\mathsf f}_s
 \left\{
 \nu_{ii}\Upsilon
 \right\}
- \frac{n B}{\langle B^2\rangle}  \left\langle u B \right\rangle 
 {\mathsf f}_c
\left\{
\nu_{ii}
\right\},
\end{eqnarray}
where the flux functions ${\mathsf f}_s(r)$ and ${\mathsf f}_c(r)$ are defined by
\begin{equation}
{\mathsf f}_s = \frac{3 \langle B^2\rangle}{4} \int_0^{B_M^{-1}} 
\frac{\lambda G }{\left\langle
  \sqrt{1-\lambda B}
 \right\rangle} \, \dd\lambda
\end{equation}
and
\begin{equation}
 {\mathsf f}_c = \frac{3 \langle B^2\rangle}{4}
 \int_0^{B_M^{-1}} 
\frac{\lambda}{\left\langle
 \sqrt{1-\lambda B}
 \right\rangle} \, \dd\lambda.
\end{equation}
In the first equality in \eq{eq:momentum_conservation_pwO_aux} we have used that $g$ vanishes for trapped particles and that it is continuous at $\lambda = B_M^{-1}$. In the second equality we have employed \eq{eq:equation_for_g_pwO_2}.

Using \eq{eq:F_pwO} in the second of term of \eq{eq:momentum_conservation_pwO} and taking the velocity integral, we obtain
\begin{eqnarray}\label{eq:momentum_conservation_pwO_aux2}
&&
\fl
- \int \nu_{ii}  v_{||} F \dd^3v
 =
 \frac{I_t}{\Psi'_t}
 \frac{nT B_m}{Ze}
 \left(
 \frac{1}{B_m^2}  - \frac{1}{B_M^2}
 \right)
\{\nu_{ii} \Upsilon\}
\sum_{i} k_i \chi_i
.
\end{eqnarray}

Multiplying \eq{eq:momentum_conservation_pwO} by $B$, and using \eq{eq:momentum_conservation_pwO_aux} and \eq{eq:momentum_conservation_pwO_aux2}, we find
\begin{eqnarray}\label{eq:momentum_conservation_pwO_times_B}
&&\fl
 u B 
=
\frac{T}{Z e}
\frac{
 \left\{
 \nu_{ii}\Upsilon
 \right\}
 }
 {
 \{\nu_{ii}\}
 }
\Bigg[
 \frac{ B^2}{\langle B^2\rangle}
 {\mathsf f}_s
-
 \frac{I_t}{\Psi'_t}
 \left(
1  - \frac{B_m^2}{B_M^2}
 \right)
\sum_{i} k_i \chi_i
\Bigg]
+ \frac{B^2}{\langle B^2\rangle}  {\mathsf f}_c  \left\langle u B \right\rangle 
.
\end{eqnarray}
Flux-surface averaging the previous equation and solving for $\langle u B \rangle$, we get
\begin{eqnarray}\label{eq:momentum_conservation_pwO_aux3}
&&
\fl
\left\langle u B \right\rangle
=
 \frac{T}{Ze}
 \frac{1}{1 - {\mathsf f}_c}
 \frac{\left\{
 \nu_{ii}\Upsilon
 \right\}
 }{\{\nu_{ii}\}}
\Bigg[
 {\mathsf f}_s
-
 \frac{I_t}{\Psi'_t}
   \left(
  1 - \frac{B_m^2}{B_M^2}
\right)
 \sum_i 
k_i
\left\langle \chi_i \right\rangle
\Bigg]
.
\end{eqnarray}
Using this result in \eq{eq:momentum_conservation_pwO_times_B},
we obtain an expression for $uB$ that we will need later on,
\begin{eqnarray}\label{eq:result_uB}
&&\fl
 u B 
=
\frac{T}{Z e}
\frac{
 \left\{
 \nu_{ii}\Upsilon
 \right\}
 }
 {
 \{\nu_{ii}\}
 }
\Bigg[
 \frac{ B^2}{\langle B^2\rangle}
\frac{{\mathsf f}_s}{1-{\mathsf f}_c}
-
 \frac{I_t}{\Psi'_t}
  \left(
  1 - \frac{B_m^2}{B_M^2}
\right)
 \sum_i 
k_i
\left(
\chi_i
+
\frac{B^2}{\langle B^2\rangle}
 \frac{ {\mathsf f}_c}{1 - {\mathsf f}_c}
\left\langle \chi_i \right\rangle
\right)
\Bigg]
.
\end{eqnarray}

Observe that inserting \eq{eq:momentum_conservation_pwO_aux3} in \eq{eq:solution_for_g}, we find the formula for $g$. Employing this and \eq{eq:F_pwO} in \eq{eq:def_g}, we determine $h$, the distribution function that enters the drift-kinetic equation \eq{eq:DKE_general}. Using these results, we work out the energy flux in subsection \ref{sec:expression_for_Q_banana_regime} and the particle flux in subsection \ref{sec:Gamma_banana_regime}.

\subsection{Energy flux in the banana regime}
\label{sec:expression_for_Q_banana_regime}

We define the radial energy flux as the energy per unit time crossing a given flux surface and denote it by $Q$. Hence, the ion radial neoclassical energy flux is given by
\begin{equation}\label{eq:def_Q}
Q = V' \left\langle
\int \frac{mv^2}{2}\bv_M\cdot\nabla r h \, \dd^3 v
\right\rangle,
\end{equation}
where $V$ is the volume enclosed by the flux surface $r$. Assuming a magnetic field perfectly optimized for radial neoclassical transport, using \eq{eq:def_Fs} and integrating by parts, we can write
\begin{equation}
Q = V' \left\langle
\int \frac{mv^2}{2} \frac{F}{ \Upsilon f_M} v_{||}\bun\cdot \nabla h \, \dd^3 v
\right\rangle.
\end{equation}
Employing the drift-kinetic equation \eq{eq:DKE_general} and recalling that $F$ is odd in the parallel velocity, we get the expression
\begin{equation}
Q = V' \left\langle
\int \frac{mv^2}{2} \frac{F}{ \Upsilon f_M} C_{ii}[h] \, \dd^3 v
\right\rangle,
\end{equation}
which, if the collision operator is given by \eq{eq:model_collision_operator}, takes the form
\begin{eqnarray}\label{eq:Q_model_col_op}
&&\fl
Q = V' \left\langle
\int \frac{mv^2}{2} \nu_{ii} \frac{F}{ \Upsilon f_M} {\cal L}[h] \, \dd^3 v
\right\rangle 
+  
\frac{m V'}{T}
\left\langle
u
\int \frac{mv^2}{2 \Upsilon} \nu_{ii} \vpar F \dd^3 v
\right\rangle.
\end{eqnarray}

Next, assume that $h$ and $F$ correspond to the results given in section \ref{sec:solution_DKE_banana_regime} for a piecewise omnigenous field. Recalling \eq{eq:momentum_conservation_pwO_aux2}, we infer
\begin{eqnarray}
&&
\fl
\int \frac{mv^2}{2\Upsilon}\nu_{ii}  v_{||} F \dd^3v
 =
-
 \frac{nTB}{Z e}
  \frac{I_t}{\Psi'_t}
  \left(
  \frac{1}{B_m^2} - \frac{1}{B_M^2}
\right)
  \left\{
  \nu_{ii}
  \frac{mv^2}{2}
\right\}
 \sum_i
k_i \chi_i,
\end{eqnarray}
so that the second term on the right-hand side of \eq{eq:Q_model_col_op} gives
\begin{eqnarray}\label{eq:Q_model_col_op_one_term_AUX}
&&\fl
\frac{m V'}{T}
\left\langle
u
\int \frac{mv^2}{2 \Upsilon} \nu_{ii} \vpar F \dd^3 v
\right\rangle =
\nonumber\\[5pt]
&&\fl
\hspace{0.5cm}
-
 \frac{m n V'}{Z e}
  \frac{I_t}{\Psi'_t}
  \left(
  \frac{1}{B_m^2} - \frac{1}{B_M^2}
\right)
  \left\{
  \nu_{ii}
  \frac{mv^2}{2}
\right\}
 \sum_i 
k_i
\left\langle
uB \chi_i
\right\rangle,
\end{eqnarray}
where $\langle u B \chi_i \rangle$ can be obtained by employing \eq{eq:result_uB},
\begin{eqnarray}\label{eq:av_uBchi_i}
&&\fl
\left\langle u B \chi_i \right\rangle
=
\frac{T}{Z e}
\frac{
 \left\{
 \nu_{ii}\Upsilon
 \right\}
 }
 {
 \{\nu_{ii}\}
 }
\Bigg[
 \frac{ B_m^2}{\langle B^2\rangle}
\frac{{\mathsf f}_s}{1-{\mathsf f}_c}
\nonumber
\\[5pt]
&&\fl
\hspace{0.5cm}
-
 \frac{I_t}{\Psi'_t}
  \left(
  1 - \frac{B_m^2}{B_M^2}
\right)
 \sum_j 
k_j
\left(
 \delta_{ij}
+
\frac{B_m^2}{\langle B^2\rangle}
 \frac{ {\mathsf f}_c}{1 - {\mathsf f}_c}
\left\langle \chi_j \right\rangle 
\right)
\Bigg] \left\langle \chi_i \right\rangle
.
\end{eqnarray}
Hence, the second term on the right-hand side of \eq{eq:Q_model_col_op} can finally be written as
\begin{eqnarray}\label{eq:Q_model_col_op_one_term}
&&\fl
\frac{m V'}{T}
\left\langle
u
\int \frac{mv^2}{2 \Upsilon} \nu_{ii} \vpar F \dd^3 v
\right\rangle =
\nonumber\\[5pt]
&&\fl
\hspace{0.5cm}
-
 \frac{V' m n T }{Z^2 e^2}
  \frac{I_t}{\Psi'_t}
  \left(
  \frac{1}{B_m^2} - \frac{1}{B_M^2}
\right)
  \left\{
  \nu_{ii}
  \frac{mv^2}{2}
\right\}
\frac{
 \left\{
 \nu_{ii}\Upsilon
 \right\}
 }
 {
 \{\nu_{ii}\}
 }
\Bigg[
 \frac{ B_m^2}{\langle B^2\rangle}
\frac{{\mathsf f}_s}{1-{\mathsf f}_c}
\sum_i 
k_i \left\langle \chi_i \right\rangle
\nonumber\\[5pt]
&&\fl
\hspace{0.5cm}
-
 \frac{I_t}{\Psi'_t}
  \left(
  1 - \frac{B_m^2}{B_M^2}
\right)
\sum_{i,j} 
k_i
k_j
\left(
 \delta_{ij}
+
\frac{B_m^2}{\langle B^2\rangle}
 \frac{ {\mathsf f}_c}{1 - {\mathsf f}_c}
\left\langle \chi_j \right\rangle 
\right)
\left\langle \chi_i \right\rangle
\Bigg].
\end{eqnarray}

Let us work out the first term on the right-hand side of \eq{eq:Q_model_col_op}. Using \eq{eq:pitch-angle-scatt_large_aspect_ratio} and \eq{eq:Jacobian_velocity_space}, and recalling that $F$ is non-zero only at points where $B = B_m$,
\begin{eqnarray}\label{eq:Q_model_col_op_another_term}
&&\hspace{-1cm}
V' \left\langle
\int \frac{mv^2}{2} \nu_{ii} \frac{F}{ \Upsilon f_M} {\cal L}[h] \, \dd^3 v
\right\rangle 
=
 \nonumber\\[5pt]
&&
V' \left\langle
\sum_\sigma \int_0^\infty  \dd v \, \pi m v^3 \nu_{ii} \int_0^{B_m^{-1}}  \dd\lambda \, \frac{F}{ \Upsilon f_M} \partial_\lambda\left(
 |v_{||}|\big\vert_m \lambda \partial_\lambda h
\right)
\right\rangle
.
\end{eqnarray}
Integrating by parts in $\lambda$ and using that the integrand vanishes at both endpoints of the integral, we get
\begin{eqnarray}\label{eq:Q_model_col_op_another_term_2}
&&\hspace{-1cm}
V' \left\langle
\int \frac{mv^2}{2} \nu_{ii} \frac{F}{ \Upsilon f_M} {\cal L}[h] \, \dd^3 v
\right\rangle 
=
 \nonumber\\[5pt]
&&
- V' \left\langle
\sum_\sigma \int_0^\infty  \dd v \, \pi m v^3 \nu_{ii} \int_0^{B_m^{-1}}  \dd\lambda \, \frac{\partial_\lambda F}{ \Upsilon f_M}
 |v_{||}|\big\vert_m \lambda \partial_\lambda h
\right\rangle
.
\end{eqnarray}
Recalling \eq{eq:F_pwO} and employing that $\partial_\lambda v_{||} = - {B v^2}/{2 v_{||}}$, we obtain an explicit expression for the derivative of $F$ with respect to $\lambda$,
\begin{eqnarray}\label{eq:dFdlambda_pwO}
&&\hspace{-1cm}
\partial_\lambda F =
\frac{m v^2}{2 Z e}
\frac{I_t}{\Psi'_t}
\Bigg[
 \frac{1}{v_{||}\vert_m}
 -
 \frac{1}{v_{||}\vert_M}
H(B_M^{-1} - \lambda)
  \Bigg]
  \Upsilon f_M \sum_i k_i \chi_i,
\end{eqnarray}
which allows us to write \eq{eq:Q_model_col_op_another_term_2} as
\begin{eqnarray}\label{eq:Q_model_col_op_another_term_3}
&&\fl
V' \left\langle
\int \frac{mv^2}{2} \nu_{ii} \frac{F}{ \Upsilon f_M} {\cal L}[h] \, \dd^3 v
\right\rangle 
=
 \nonumber\\[5pt]
&&
\fl
\hspace{0.5cm}
- V' \left\langle
\frac{\pi m^2}{2 Z e}
\frac{I_t}{\Psi'_t}
\sum_\sigma \sigma \int_0^\infty  \dd v \,  v^5 \nu_{ii} \int_0^{B_m^{-1}}  \dd\lambda \, 
 \lambda \partial_\lambda h
   \sum_i k_i \chi_i
\right\rangle
 \nonumber\\[5pt]
&&
\fl
\hspace{0.5cm}
+ V' \left\langle
\frac{\pi m^2}{2 Z e}
\frac{I_t}{\Psi'_t}
\sum_\sigma \sigma \int_0^\infty  \dd v \,  v^5 \nu_{ii} \int_0^{B_M^{-1}}  \dd\lambda \, 
 \frac{|v_{||}|\big\vert_m}{|v_{||}|\vert_M}
  \lambda \partial_\lambda h
   \sum_i k_i \chi_i
\right\rangle
.
\end{eqnarray}
Employing that $h = g + F$, and that $g$ does not depend on $\theta$ and $\zeta$ and vanishes for trapped particles,
\begin{eqnarray}\label{eq:Q_model_col_op_another_term_3bis}
&&\fl
V' \left\langle
\int \frac{mv^2}{2} \nu_{ii} \frac{F}{ \Upsilon f_M} {\cal L}[h] \, \dd^3 v
\right\rangle 
=
 \nonumber\\[5pt]
&&
\fl
\hspace{0.5cm}
- V' 
\frac{\pi m^2}{2 Z e}
\frac{I_t}{\Psi'_t}
 \sum_i k_i
   \left\langle
   \chi_i
\right\rangle
\sum_\sigma \sigma \int_0^\infty  \dd v \,  v^5 \nu_{ii} \int_0^{B_M^{-1}}  \dd\lambda \, 
 \lambda \partial_\lambda g
\nonumber\\[5pt]
&&
\fl
\hspace{0.5cm}
- V' \left\langle
\frac{\pi m^2}{2 Z e}
\frac{I_t}{\Psi'_t}
\sum_\sigma \sigma \int_0^\infty  \dd v \,  v^5 \nu_{ii} \int_0^{B_m^{-1}}  \dd\lambda \, 
 \lambda \partial_\lambda F
   \sum_i k_i \chi_i
\right\rangle
 \nonumber\\[5pt]
&&
\fl
\hspace{0.5cm}
+ V'
\frac{\pi m^2}{2 Z e}
\frac{I_t}{\Psi'_t}
 \sum_i k_i
    \left\langle
   \chi_i
\right\rangle
\sum_\sigma \sigma \int_0^\infty  \dd v \,  v^5 \nu_{ii} \int_0^{B_M^{-1}}  \dd\lambda \, 
 \frac{|v_{||}|\big\vert_m}{|v_{||}|\vert_M}
  \lambda \partial_\lambda g
 \nonumber\\[5pt]
&&
\fl
\hspace{0.5cm}
+ V' \left\langle
\frac{\pi m^2}{2 Z e}
\frac{I_t}{\Psi'_t}
\sum_\sigma \sigma \int_0^\infty  \dd v \,  v^5 \nu_{ii} \int_0^{B_M^{-1}}  \dd\lambda \, 
 \frac{|v_{||}|\big\vert_m}{|v_{||}|\vert_M}
  \lambda \partial_\lambda F
   \sum_i k_i \chi_i
\right\rangle
.
\end{eqnarray}
Using expressions \eq{eq:equation_for_g_pwO_2} and \eq{eq:dFdlambda_pwO} for $\partial_\lambda g$ and $\partial_\lambda F$, respectively, and \eq{eq:momentum_conservation_pwO_aux3} for $\left\langle u B \right\rangle$, we find
\begin{eqnarray}\label{eq:Q_model_col_op_another_term_4}
&&\fl
V' \left\langle
\int \frac{mv^2}{2} \nu_{ii} \frac{F}{ \Upsilon f_M} {\cal L}[h] \, \dd^3 v
\right\rangle 
=
 \nonumber\\[5pt]
&&
\fl
\hspace{0.5cm}
\frac{V'  m nT}{Z^2 e^2}
\Bigg[
\frac{3}{4}
\frac{I_t^2}{\Psi^{'2}_t}
\left( \sum_i k_i
   \left\langle
   \chi_i
\right\rangle
\right)^2
 \left\{\nu_{ii}  \frac{m v^2}{2} \Upsilon \right\}  \int_0^{B_M^{-1}}
\frac{\lambda}{\left\langle
 \sqrt{1-\lambda B}
 \right\rangle}
  \left(
    1 - 2 \sqrt{\frac{1 - \lambda B_m}{1 - \lambda B_M}}
 \right)
 \,
 \dd\lambda
\nonumber\\[5pt]
&&
\fl
\hspace{0.5cm}
+
\frac{3}{4}
\frac{I_t^2}{\Psi^{'2}_t}
\left( \sum_i k_i
    \left\langle
   \chi_i
\right\rangle
\right)^2
   \left\{ \nu_{ii}  \frac{m v^2}{2}  \Upsilon \right\} 
  \int_0^{B_M^{-1}}  
  \frac{\lambda}{\left\langle
 \sqrt{1-\lambda B}
 \right\rangle}
 \frac{1-\lambda B_m}{1-\lambda B_M}
  \, 
 \dd\lambda
  \nonumber\\[5pt]
&&
\fl
\hspace{0.5cm}
- 
\frac{I_t^2}{\Psi_t^{'2}}
\sum_i k_i^2
   \left\langle
   \chi_i
\right\rangle
\left\{ \nu_{ii} \frac{m v^2}{2}  \Upsilon \right\}
\left(
 \frac{1}{B_m^2}
 -
\frac{1}{B_M^2}
  \right)
 \nonumber\\[5pt]
&&
\fl
\hspace{0.5cm}
+ 
\frac{3}{4}
\frac{I_t^2}{\Psi_t^{'2}}
 \sum_i k_i^2
   \left\langle
   \chi_i
\right\rangle
 \left\{ \nu_{ii} \frac{m v^2}{2} \Upsilon \right\}
\int_0^{B_M^{-1}}
 \frac{\lambda}{\sqrt{1-\lambda B_M}}
\left(
1
 -
\sqrt{\frac{1 - \lambda B_m}{1 - \lambda B_M}}
  \right)  
   \dd\lambda 
 \nonumber\\[5pt]
&&
\fl
\hspace{0.5cm}
+  
\frac{3}{4}
\frac{I_t}{\Psi'_t}
 \sum_i k_i
   \left\langle
   \chi_i
\right\rangle
\left\{ \nu_{ii}  \frac{m v^2}{2} \right\}
 \frac{\left\{
 \nu_{ii}\Upsilon
 \right\}
 }{\{\nu_{ii}\}}
 \frac{1}{1 - {\mathsf f}_c}
\left(
 {\mathsf f}_s
-
 \frac{I_t}{\Psi'_t}
   \left(
  1 - \frac{B_m^2}{B_M^2}
\right)
 \sum_j 
k_j
\left\langle \chi_j \right\rangle
\right)
 \nonumber\\[5pt]
&&
\fl
\hspace{0.5cm}
\times \int_0^{B_M^{-1}}  
\frac{\lambda}{\left\langle
 \sqrt{1-\lambda B}
 \right\rangle}
 \left(
 1
 -
  \sqrt{\frac{1 - \lambda B_m}{1 - \lambda B_M}}
 \right)
 \,
 \dd\lambda
 \Bigg]
.
\end{eqnarray}
Hence, we have worked out the two terms on the right-hand side of \eq{eq:Q_model_col_op}. Using \eq{eq:Q_model_col_op_one_term} and \eq{eq:Q_model_col_op_another_term_4}, and defining the flux functions
\begin{eqnarray}\label{eq:A}
&&
\fl
A
=
\frac{3B_M^2}{4}
\frac{I_t^2}{\Psi^{'2}_t}
\left( \sum_i k_i
   \left\langle
   \chi_i
\right\rangle
\right)^2
 \int_0^{B_M^{-1}}
\frac{\lambda}{\left\langle
 \sqrt{1-\lambda B}
 \right\rangle}
  \left(
    1 - 2 \sqrt{\frac{1 - \lambda B_m}{1 - \lambda B_M}}
 \right)
 \,
 \dd\lambda
\nonumber\\[5pt]
&&
\fl
\hspace{0.5cm}
+
\frac{3B_M^2}{4}
\frac{I_t^2}{\Psi^{'2}_t}
\left( \sum_i k_i
    \left\langle
   \chi_i
\right\rangle
\right)^2
  \int_0^{B_M^{-1}}  
  \frac{\lambda}{\left\langle
 \sqrt{1-\lambda B}
 \right\rangle}
 \frac{1-\lambda B_m}{1-\lambda B_M}
  \, 
 \dd\lambda
  \nonumber\\[5pt]
&&
\fl
\hspace{0.5cm}
-  
\frac{B_M^2}{B_m^2}
\frac{I_t^2}{\Psi_t^{'2}}
\left(
1 -
\frac{B_m^2}{B_M^2}
  \right)
  \sum_i k_i^2
   \left\langle
   \chi_i
\right\rangle
 \nonumber\\[5pt]
&&
\fl
\hspace{0.5cm}
+ 
\frac{3 B_M^2}{4}
\frac{I_t^2}{\Psi_t^{'2}}
 \sum_i k_i^2
   \left\langle
   \chi_i
\right\rangle
\int_0^{B_M^{-1}}
 \frac{\lambda}{\sqrt{1-\lambda B_M}}
\left(
1
 -
\sqrt{\frac{1 - \lambda B_m}{1 - \lambda B_M}}
  \right)  
   \dd\lambda 
\end{eqnarray}
and
\begin{eqnarray}\label{eq:U}
&&\fl
U
=
\frac{3 B_M^2}{4}
\frac{I_t}{\Psi'_t}
 \sum_i k_i
   \left\langle
   \chi_i
\right\rangle
 \frac{1}{1 - {\mathsf f}_c}
\left[
 {\mathsf f}_s
-
 \frac{I_t}{\Psi'_t}
   \left(
  1 - \frac{B_m^2}{B_M^2}
\right)
 \sum_j 
k_j
\left\langle \chi_j \right\rangle
\right]
 \nonumber\\[5pt]
&&
\fl
\hspace{0.5cm}
\times \int_0^{B_M^{-1}}  
\frac{\lambda}{\left\langle
 \sqrt{1-\lambda B}
 \right\rangle}
 \left(
 1
 -
  \sqrt{\frac{1 - \lambda B_m}{1 - \lambda B_M}}
 \right)
 \,
 \dd\lambda
 \nonumber\\[5pt]
&&\fl
\hspace{0.5cm}
+
\frac{B_M^2}{B_m^2}
  \frac{I_t}{\Psi'_t}
  \left(
 1  - \frac{B_m^2}{B_M^2}
\right)
 \Bigg[
 \frac{I_t}{\Psi'_t}
  \left(
  1 - \frac{B_m^2}{B_M^2}
\right)
\sum_{i,j} 
k_i
k_j
\left(
 \delta_{ij}
+
\frac{B_m^2}{\langle B^2\rangle}
 \frac{ {\mathsf f}_c}{1 - {\mathsf f}_c}
\left\langle \chi_j \right\rangle 
\right)
\left\langle \chi_i \right\rangle
\nonumber\\[5pt]
&&\fl
\hspace{0.5cm}
- \frac{ B_m^2}{\langle B^2\rangle}
\frac{{\mathsf f}_s}{1-{\mathsf f}_c}
\sum_i 
k_i \left\langle \chi_i \right\rangle
\Bigg],
\end{eqnarray}
we can finally write
\begin{equation}\label{eq:result_Q}
Q = 
V' \frac{m n T}{Z^2 e^2 B_M^2}
\Bigg(
\left\{
\nu_{ii}\frac{mv^2}{2}
\Upsilon
\right\}
A
+
\left\{
\nu_{ii}\frac{mv^2}{2}
\right\}
  \frac{\left\{
 \nu_{ii}\Upsilon
 \right\}
 }{\{\nu_{ii}\}}
U
 \Bigg)
\end{equation}
for the energy flux in the banana regime of a piecewise omnigenous stellarator. Note that $U = 0$ if $u = 0$; i.e. if the model collision operator \eq{eq:model_collision_operator} is not forced to conserve momentum.

The most salient feature of expression \eq{eq:result_Q} is that it predicts a very different size for $Q$ depending on the value of $\iota - a_i$, a fact that should be taken into account when optimizing stellarator magnetic configurations based on piecewise omnigenity. Specifically, $Q$ becomes large if $|\iota - a_1|$ or $|\iota - a_2|$ are small. In order to show this, let us assume that $|\iota - a_1|$ is small. From \eq{eq:del_k_i}, we deduce that $k_1$ diverges as
\begin{equation}\label{eq:k_1_div}
k_1 \propto \frac{1}{\iota - a_1},
\end{equation}
and from inspection of the sketch in figure \ref{fig:regions_1_and_2}, we realize that the area of region 1 is proportional to $\iota - a_1$, so that $\left\langle \chi_1 \right\rangle$ vanishes as
\begin{equation}\label{eq:chi_1_van}
\left\langle \chi_1 \right\rangle \propto  \iota - a_1.
\end{equation}
Using \eq{eq:k_1_div} and \eq{eq:chi_1_van}, we can identify the largest terms entering expression \eq{eq:result_Q} for $Q$ when $\iota - a_1$ tends to zero. The largest contributions come from the terms in \eq{eq:A} and \eq{eq:U} that are proportional to $k_1^2 \left\langle \chi_1 \right\rangle$, which diverges as $1/(\iota - a_1)$. Hence, for sufficiently small  $|\iota - a_1|$, 
\begin{equation}\label{eq:Q_div}
Q \propto \frac{1}{\iota - a_1}.
\end{equation}
In section \ref{sec:numerical simulations} we will confirm the correctness of \eq{eq:result_Q} and, in particular, the accuracy of the prediction \eq{eq:Q_div} through numerical simulations of neoclassical transport.


\subsection{Particle flux and radial electric field in the banana regime}
\label{sec:Gamma_banana_regime}

We define the ion radial neoclassical particle flux $\Gamma$ as
\begin{equation}\label{eq:def_Gamma}
\Gamma = V' \left\langle
\int \bv_M\cdot\nabla r h \, \dd^3 v
\right\rangle.
\end{equation}
Proceeding along the same lines that led to the expression for the energy flux in subsection \ref{sec:expression_for_Q_banana_regime}, we obtain
\begin{equation}\label{eq:result_Gamma}
\Gamma = 
V' \frac{m n T}{Z^2 e^2 B_M^2}
\left(
A
+
U
 \right)
 \left\{
\nu_{ii}
\Upsilon
\right\}
\end{equation}
for the radial particle flux in the banana regime in piecewise omnigenous fields. The radial electric field is determined by imposing the ambipolarity condition, $\Gamma = 0$, which in this case implies
\begin{equation}
\left\{
\nu_{ii}
\Upsilon
\right\}
=
0.
\end{equation}
Using the definition \eq{def:operation_v} on the left-hand side of this equation and taking the integrals in $v$, one obtains
\begin{equation}\label{eq:expression_Er}
E_r = \frac{T}{Ze} \left(
\frac{n'}{n} - 0.17 \frac{T'}{T}
\right),
\end{equation}
which coincides with the result obtained in \cite{Landreman2012} for omnigenous magnetic fields that are not quasisymmetric. Whereas in a generic stellarator $E_r < 0$ is usually expected in the core of fusion-grade plasmas~\cite{Beidler2011}, expression \eq{eq:expression_Er} admits solutions with $E_r > 0$ for peaked temperature profiles as long as the density profile is sufficiently flat. In section \ref{sec:numerical simulations}, using numerical simulations, we will discuss the applicability of the analytical result \eq{eq:expression_Er}.

\section{Comparison of analytical results with numerical simulations}
\label{sec:numerical simulations}

In order to assess the accuracy and practical relevance of the analytical expressions derived in subsections \ref{sec:Gamma_banana_regime} and \ref{sec:expression_for_Q_banana_regime}, in this section we present comparisons with numerical simulations using the neoclassical code \texttt{MONKES}~\cite{Escoto2024}. In subsection \ref{sec:parameterization_approx_pwO_fields} we introduce the parameterization of the model magnetic fields that will be used in the numerical calculations as well as the so-called monoenergetic transport coefficient often employed to express the radial neoclassical fluxes. In subsection \ref{sec:numerical_results}, we present the results of the numerical simulations.

\subsection{Parameterization of approximately piecewise omnigenous fields and monoenergetic transport coefficient}
\label{sec:parameterization_approx_pwO_fields}

\begin{figure}
\centering
\includegraphics[width=\linewidth]
{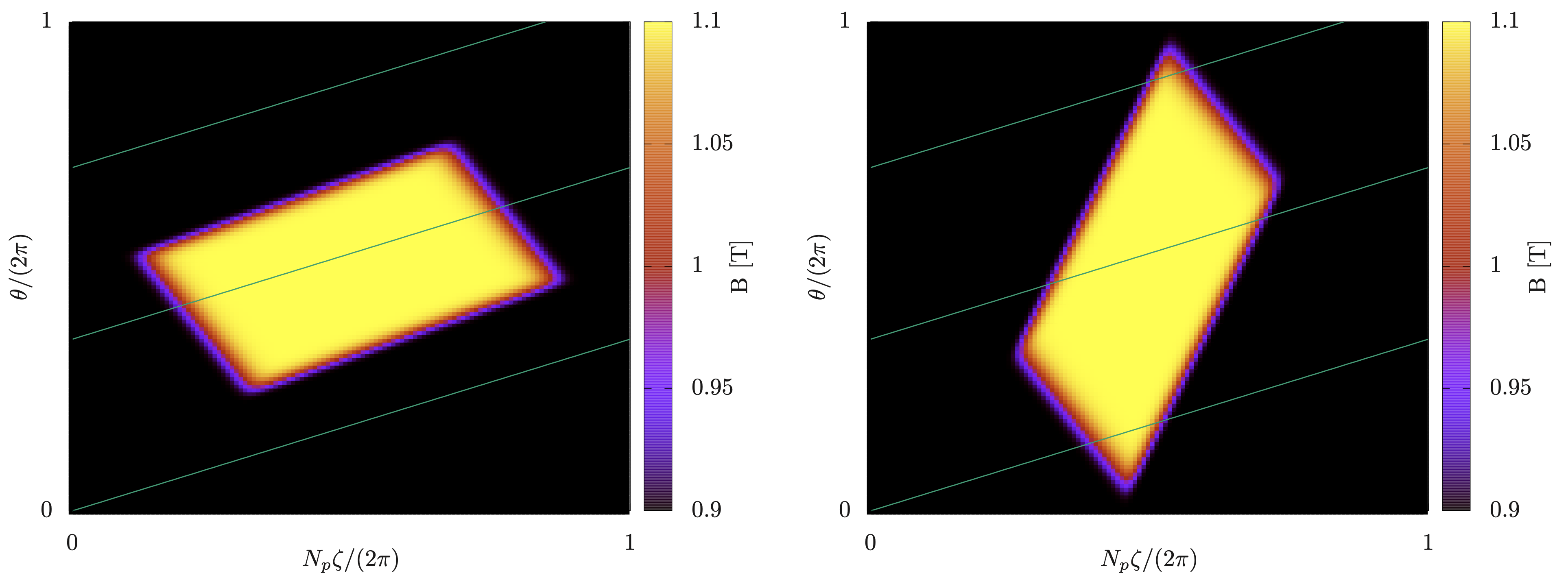}
\caption{$B$ for two examples of the approximately piecewise omnigenous magnetic fields used in the neoclassical simulations of section \ref{sec:numerical simulations}. Here, $a_1 = 0.406$ (left) and $a_1 = 2.306$ (right). The definition of $a_1$ and the value of the rest of the parameters that define $B(\theta, \zeta)$ are given in the text.}
\label{fig:B_examples}
\end{figure}

We employ the parameterization of prototypical piecewise omnigenous fields given in \cite{Velasco2024}. Namely,
\begin{eqnarray}\label{eq:B_pwO_parameterization}
&&\fl
\frac{B - B_m}{B_M - B_m} = 
\exp\left[
-\left(\frac{\zeta - \zeta_c + t_1(\theta - \theta_c)}{w_1}\right)^{2q}
-\left(\frac{\theta - \theta_c + t_2(\zeta - \zeta_c)}{w_2}\right)^{2q}
\right]
\end{eqnarray}
and
\begin{equation}
\iota =
\left( \frac{\pi (1 - t_1 t_2)}{N_p w_1} -1 \right)^{-1} t_2,
\end{equation}
where $q$, $\zeta_c$, $\theta_c$, $t_1$, $t_2$, $w_1$ and $w_2$ are free parameters. In what follows, we take $q = 10$, $B_M = 1.1 $ T, $B_m = 0.9 $ T, $N_p = 1$, $\theta_c = \pi$, $\zeta_c = \pi / N_p = \pi$, $w_2 = \pi$, $w_1 = 0.892 \pi$, $\iota= 0.351$. This model magnetic field is exactly piecewise omnigenous in the limit $q \to \infty$, and only approximately piecewise omnigenous for finite $q$. Below, we provide simulations for the radial neoclassical fluxes and radial electric field scanning, among other parametres, in $a_1$, a quantity that, as shown in section \ref{sec:Q_banana_regime}, can strongly change the level of banana transport. Note that in the parameterization \eq{eq:B_pwO_parameterization}, $a_1 = - 1/t_1$. In figure \ref{fig:B_examples} we plot $B$ for the smallest and largest values of $a_1$ employed in the simulations. We will always set $I_t = 0$, where $I_t$ was introduced in \eq{eq:Boozer_covariant}.

Results from neoclassical simulations are often presented by using the so-called monoenergetic coefficients, whose definition can be found, for example, in \cite{Beidler2011}. The monoenergetic coefficient usually denoted by $D_{11}$ encodes the information to write the radial neoclassical fluxes produced by the drift-kinetic equation \eq{eq:DKE_general} when the momentum conservation term is ignored. For $u = 0$ and for any value of the collisionality, $Q$ and $\Gamma$ can be expressed as
\begin{eqnarray}\label{eq:Q_D11}
&& Q =
-  \frac{3 n TV'}{2}\{ D_{11} \Upsilon\}
\end{eqnarray}
and
\begin{eqnarray}\label{eq:Gamma_D11}
&& \Gamma =
-  \frac{3 n V'}{2}\left\{ D_{11} \frac{2T}{mv^2}
\Upsilon
\right\}
.
\end{eqnarray}
In the banana regime of piecewise omnigenous stellarators, the expression for $D_{11}$ can be read off by comparing \eq{eq:result_Q} for $u = 0$ with \eq{eq:Q_D11} or \eq{eq:result_Gamma} for $u = 0$ with \eq{eq:Gamma_D11}. The result is
\begin{equation}\label{eq:D11_pwO_banana}
D_{11} = -  \frac{\iota A  v^3}{3 R \Omega_M^2}
\nu_*.
\end{equation}
Below, it will be convenient to employ $D_{11}^* : = R \Omega_M^2 D_{11}/ v^3$. When $D_{11}$ is given by the analytical expression \eq{eq:D11_pwO_banana} for the banana regime of a prototypical piecewise omnigenous field, $D_{11}^*$ reads
\begin{equation}\label{eq:D11*_pwO_banana}
D_{11}^* =  -  \frac{\iota A}{3} \nu_*
 .
\end{equation}


\subsection{Numerical results}
\label{sec:numerical_results}

In this subsection, we present the results obtained from \texttt{MONKES} simulations and their comparison with analytical results. We will use the magnetic fields described in subsection \ref{sec:parameterization_approx_pwO_fields}, and will take single-charged ions with $Z = 1$, stellarator minor radius $a = 1.5$ m and major radius $R = 15$ m.

\begin{figure}
\centering
\includegraphics[width=0.85\linewidth]
{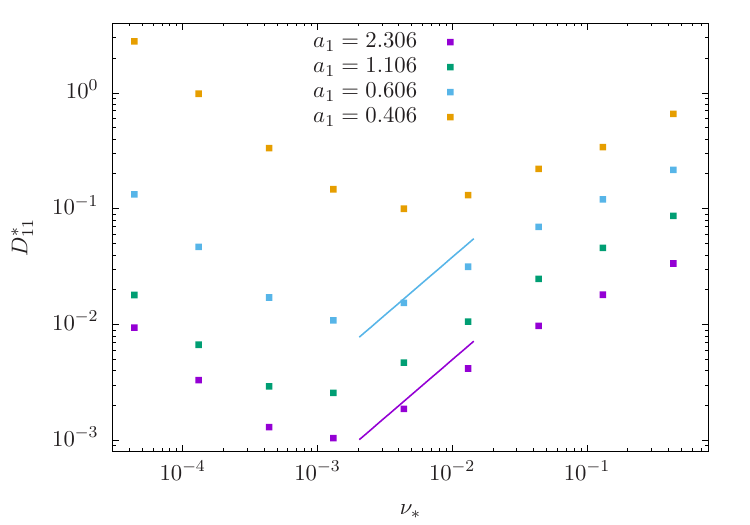}
\caption{$D_{11}^*$ versus $\nu_*$ for different values of the parameter $a_1$ and $E_r = 0$. Dots are simulation results and lines correspond to the evaluation of the analytical expression \eq{eq:D11*_pwO_banana}. Note that the low-collisionality condition $\nu_* \ll 1$ can be refined if the aspect ratio is large~\cite{Calvo2018}, so that it becomes $\nu_* \ll (a/R)^{3/2}$. In our numerical examples, $(a/R)^{3/2} \simeq 0.03$. Hence, the agreement shown in the figure between the numerical and analytical calculations takes place in the expected region of validity of the asymptotic expansions.}
\label{fig:d11star_vs_nustar}
\end{figure}

\begin{figure}
  \centering
  \includegraphics[width=0.85\linewidth]
  {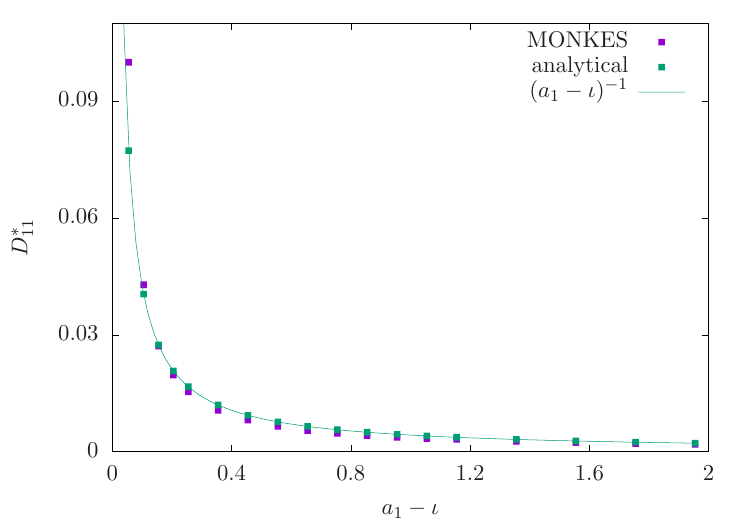}
  \caption{$D_{11}^*$ versus $a_1 - \iota$ from simulations and from the evaluation of the analytical expression \eq{eq:D11*_pwO_banana}. Here, $E_r = 0$ and $\nu_* = 5 \times 10^{-3}$}.
  \label{fig:d11star_vs_iota}
\end{figure}

In figure \ref{fig:d11star_vs_nustar} we plot \texttt{MONKES} results for $D_{11}^*$ as a function of $\nu_*$ for magnetic fields with different values of $\iota - a_1$. Note that, as explained in subsection \ref{sec:parameterization_approx_pwO_fields}, the magnetic fields employed in the numerical simulations are only approximately piecewise omnigenous and, therefore, give $1/\nu$ transport at sufficiently low collisionality\footnote{This $1/\nu$ transport is caused by the fact that the pieces of the flux surface that are locally omnigenous for $q\to\infty$ are only approximately locally omnigenous for finite $q$. Specifically, the deviation from exact piecewise omnigenity for finite $q$ is mainly due to the shape of the $B$ contours in the region of the flux surface around the corners of the parallelograms.}. For $a_1 = 2.306$ and $a_1 = 0.606$, $D_{11}^*$ given by the analytical expression  \eq{eq:D11*_pwO_banana} is also represented. The value of the banana transport predicted by the analytical calculations is remarkably accurate. As expected, transport when $a_1 = 0.406$, a case in which two sides of the parallelogram are almost aligned with the field lines, is much larger than for $a_1 = 2.306$. The numerical simulations of figure \ref{fig:d11star_vs_nustar} also show that, when the field is not exactly piecewise omnigenous and $\iota - a_1$ gets small, the range of collisionalities in which a banana regime is observed shrinks, something that is very clear in the curve corresponding to $a_1 = 0.406$. The  prediction \eq{eq:Q_div} of the $(\iota - a_1)^{-1}$ dependence of the size of the energy flux is confirmed in figure  \ref{fig:d11star_vs_iota}.

\begin{figure}
  \centering
  \includegraphics[width=0.85\linewidth]
  {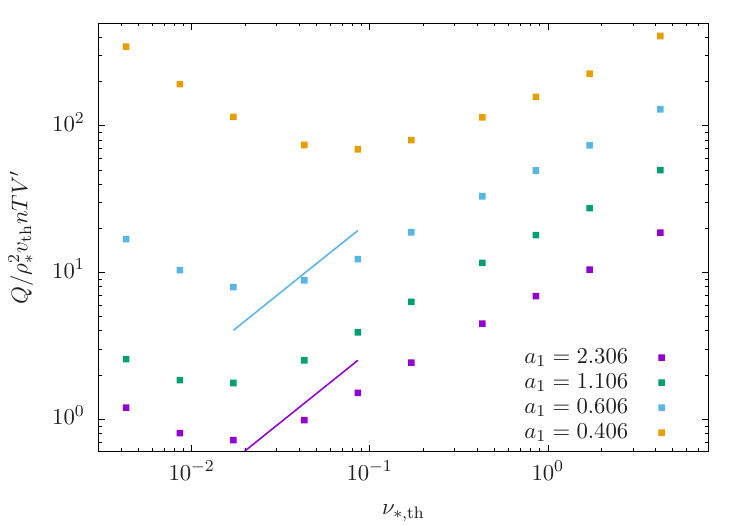}
  \caption{Normalized radial energy flux versus $\nu_{*,\rm th}$. The density $n$ is varied while keeping $T = 2 $ keV,  $a n'/n = a T'/T = -1$ and $E_r = 0$. Dots are simulation results and lines correspond to the evaluation of the analytical expression \eq{eq:result_Q}.}
  \label{fig:Q_vs_nustar}
\end{figure}

For completeness, in figure \ref{fig:Q_vs_nustar} we show calculations of the energy flux (including, in particular, momentum conservation) as a function of
\begin{equation}
\nu_{*,\rm th} := \nu_{ii, \rm th} R/\iota v_{\rm th},
\end{equation}
where $\nu_{ii, \rm th}$ is given by evaluating the ion-ion collision frequency \eq{eq:def_nuii} at $v = v_{\rm th}$. Again, the agreement between analytical and numerical calculations is satisfactory and the dependence of $Q$ on $a_1$ is the same as that exhibited by $D_{11}^*$ in figure \ref{fig:d11star_vs_nustar}.

\begin{figure}
  \centering
  \includegraphics[width=0.85\linewidth]
  {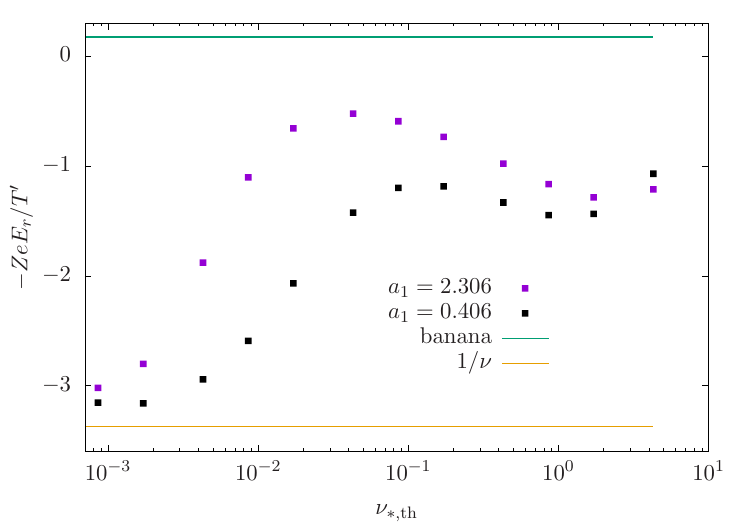}
  \caption{Normalized radial electric field versus $\nu_{*,\rm th}$ for $a_1 = 0.406$ and $a_1 = 2.306$. The density $n$ is varied while keeping $T = 2 $ keV,  $a n'/n = 0$ and $aT'/T = -1$. For reference, the value of $-Z e E_r / T'$ that would be obtained in a pure $1/\nu$ regime~\cite{Connor1973}  and the value in the banana regime given by \eq{eq:expression_Er} are included.}
  \label{fig:delta12_vs_nustar}
\end{figure}

Finally, in figure \ref{fig:delta12_vs_nustar} we show the results of \texttt{MONKES} simulations for $- Ze E_r / T'$ as a function of $\nu_{*,\rm th}$ when $a_1 = 0.406$ and $a_1 = 2.306$. The parameters are such that  \eq{eq:expression_Er} predicts $E_r > 0$. This analytical prediction for exactly piecewise omnigenous fields is not reproduced by simulations in approximately piecewise omnigenous fields, but the numerical results for $E_r$ approach (and take moderately small negative values) the analytical value at $\nu_{*,\rm th}$ around $5\times 10^{-2}$ when $a_1 = 2.306$. For $a_1 = 0.406$, the banana regime is narrower in $\nu_*$ (recall figure \ref{fig:d11star_vs_nustar}) and the contribution of the $1/\nu$ regime spoils the banana regime analytical prediction more easily.

\section{Conclusions}
\label{sec:conclusions}

Recently, piecewise omnigenous fields have been introduced and identified as a new class of optimized stellarator magnetic fields, which, in particular, do not exhibit a $1/\nu$ regime in the low-collisionality radial neoclassical fluxes. Like in axisymmetric tokamaks and omnigenous stellarators, piecewise omnigenous stellarator transport has a banana regime, where the low-collisionality radial  fluxes scale linearly with the collisionality. In this paper, banana transport in piecewise omnigenous fields has been studied in detail. The energy and particle radial fluxes, and the radial electric field, have been computed analytically in exactly piecewise omnigenous fields and compared with neoclassical simulations in approximately piecewise omnigenous fields. The analytical results predict and the numerical simulations confirm that, within the family of piecewise omnigenous fields, the level of banana transport can vary strongly depending on certain geometrical features, which should be taken into account for stellarator optimization purposes. As for the radial electric field, the analytical expression admits positive ion roots for reactor-relevant plasma gradients. Numerical simulations show that this is unlikely to be attainable in practice, but moderately small negative radial electric fields might be possible, which could be relevant for impurity transport.

\ack

This work has been carried out within the framework of the EUROfusion Consortium, funded by the European Union via the Euratom Research and Training Programme (Grant Agreement No 101052200 EUROfusion). Views and opinions expressed are however those of the author(s) only and do not necessarily reflect those of the European Union or the European Commission. Neither the European Union nor the European Commission can be held responsible for them. This work was supported by the U.S. Department of Energy under contract number DE-AC02-09CH11466. The United States Government retains a non-exclusive, paid-up, irrevocable, world-wide license to publish or reproduce the published form of this manuscript, or allow others to do so, for United States Government purposes. This research was supported in part by grant PID2024- 155558OB-I00, funded by Ministerio de Ciencia, Innovación y Universidades / Agencia Estatal de Investigación / 10.13039/501100011033 and by ERDF/EU. The authors are grateful to the developers of the codes MONKES and Neotransp. Calculations for this work made use of computational resources at Xula (CIEMAT) and Raven (MPG).

\appendix

\section{Radial energy transport in the $1/\nu$ regime}
\label{sec:1overnu_general}

The goal of this appendix is to provide an explicit proof that piecewise omnigenous fields do not give $1/\nu$ transport. For this, we find it convenient to work out in detail the expression for the radial energy flux in the $1/\nu$ regime in a general stellarator magnetic field, paying special attention to the treatment of junctures between different trapping wells. We will show that junctures do not give a finite contribution to the $1/\nu$ energy flux. Then, it will be easy to deduce the desired result for piecewise omnigenous fields.

Let us assume a generic (i.e. not necessarily optimized) large-aspect-ratio stellarator magnetic field and expand \eq{eq:DKE_general} in $\nu_* \ll 1$. In what follows, we will often employ spatial coordinates $\{r,\alpha,\ell\}$ adapted to the magnetic field, where $\alpha$ is a poloidal angle labeling magnetic field lines and $\ell$ is the arc length of field lines. These coordinates are related to Boozer coordinates $\{r,\theta,\zeta\}$ through $\alpha = \theta - \iota(r)\,\zeta$ and $ {\mathrm{d}\ell}/{\mathrm{d}\zeta}
  = {1}/{\bun\cdot\nabla\zeta}$. To lowest order in an expansion in $\nu_* \ll 1$, equation \eq{eq:DKE_general} implies $h \equiv 0$ for passing particles and $h \equiv h(r,\alpha,v,\lambda)$ for trapped particles~\cite{Herbemont_2022}.
  
It is convenient to introduce a discrete index $w$ that labels all trapping wells for given $\alpha$ and $\lambda$. One can show~\cite{Herbemont_2022} that the drift-kinetic equation that determines the distribution function $h_w$ in each trapping well is
\begin{equation}
  \partial_\lambda \left(D_w \partial_\lambda h_w \right)
  = \partial_\alpha J_w,
  \label{eq:DKE-w}
\end{equation}
where
\begin{equation}
  J_w(r,\alpha,v,\lambda)
  = 2\int_{l_{b1}}^{l_{b2}} | \vpar | \mathrm{d}\ell
\end{equation}
is the second adiabatic invariant, $l_{b1}$ and $l_{b12}$ are the
bounce points of the trapped trajectory and
\begin{equation}
D_w(r,\alpha,v,\lambda) = \frac{4Ze\Psi'_t \nu_{ii}}{mv^2\Upsilon f_M} \lambda \int_{l_{b1}}^{l_{b2}} \frac{|\vpar|}{B}\dd \ell.
\end{equation}

In terms of the solution to the drift-kinetic equation in the $1/\nu$ regime (i.e. in terms of the solution to the equations \eq{eq:DKE-w}), the radial energy flux can be expressed as
\begin{equation}
  Q = \frac{\pi m^{2}}{2 Z e}
      \sum_{w}\int_0^\infty \dd v \, v^5 \int_{B_M^{-1}}^{B_m^{-1}} \dd\lambda \int_0^{2\pi} \dd \alpha \, \partial_\alpha J_w \, h_w.
  \label{eq:Q-general}
\end{equation}

\begin{figure}
  \centering
  \includegraphics[width=0.7\linewidth]
  {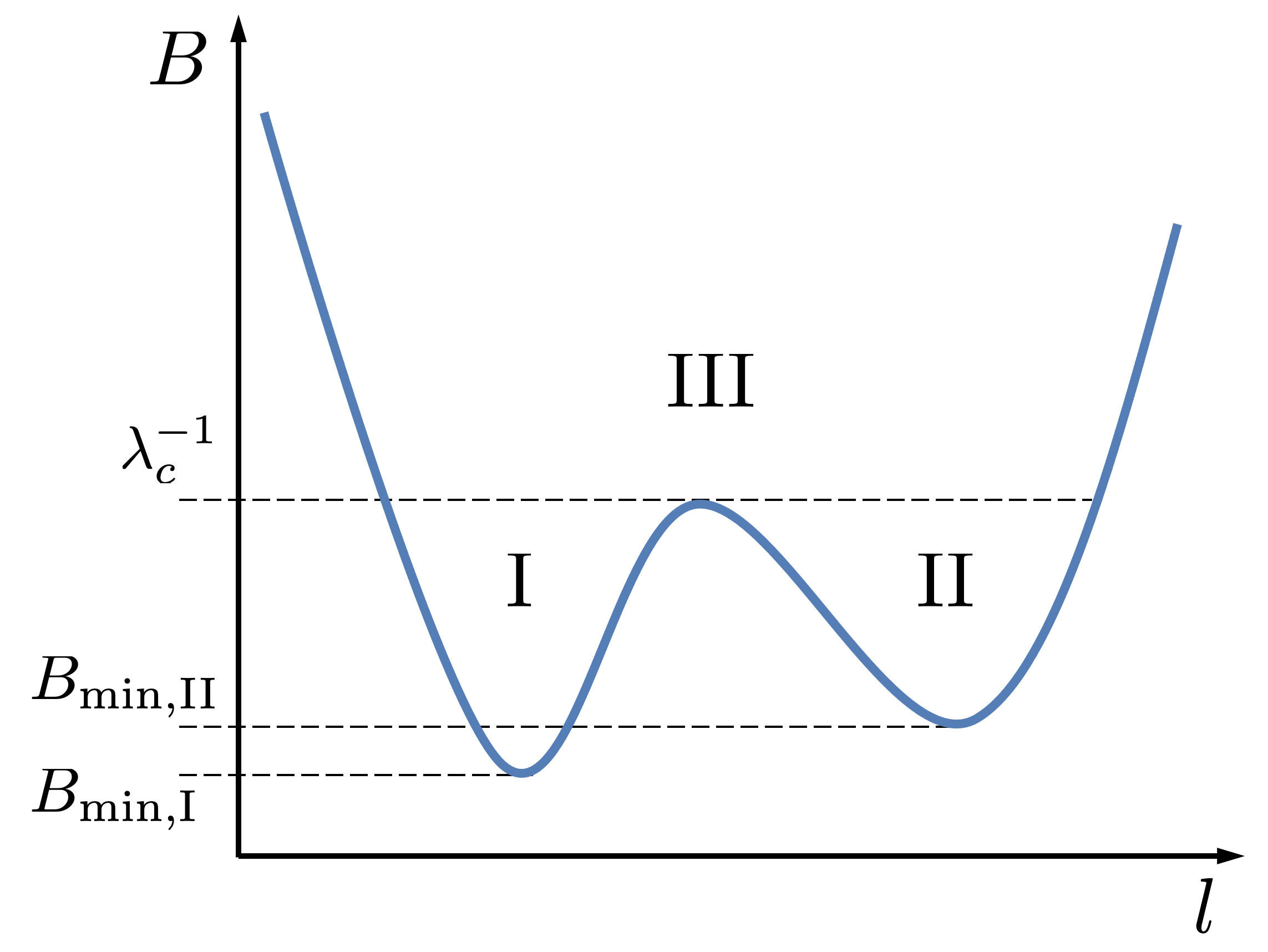}
  \caption{Sketch of a juncture between three trapping wells, labeled $\rm I$, $\rm II$ and $\rm III$. The juncture is located at $B = \lambda_c^{-1}$.}
  \label{fig:wells}
\end{figure}

Equations \eq{eq:DKE-w} must be integrated imposing the regularity condition  $D_w \partial_\lambda h_w = 0$ at the bottom of each trapping well and the functions $h_w$ must be continuous across junctures between different wells. However, continuity across junctures is not sufficient to construct the trapped ion distribution function, which we denote by $h$ and which is defined for $B_M^{-1} \le \lambda \le B_m^{-1}$, where $B_M$ and $B_m$ are the maximum and minimum values of $B$ on the flux surface $r$. In addition to continuity, we need another condition for the derivatives of $h$ with respect to lambda.

Consider a typical juncture between three wells,
$w=\mathrm{I},\mathrm{II},\mathrm{III}$, sketched in figure \ref{fig:wells}. The functions
$h_{\mathrm{I}}$, $h_{\mathrm{II}}$ and $h_{\mathrm{III}}$ correspond to the three wells that are in contact with the juncture located at $\lambda = \lambda_{\mathrm{c}}(\alpha)$, where we have emphasized that the value of the pitch-angle coordinate that locates the juncture can depend on $\alpha$ (there can be values of $\alpha$ for which the juncture does not exist). The function $h$ is continuous, but
$\partial_\lambda h$ has, in general, a jump at 
$\lambda_{\mathrm{c}}$. The size of the jump can be obtained by integrating \eq{eq:DKE-w} across
$\lambda_{\mathrm{c}}$ and using that the quantity
\begin{equation}\label{eq:Jhat}
  \widehat{J}(r,\alpha,v,\lambda)
  = \sum_{w} J_{w}(r,\alpha,v,\lambda),
\end{equation}
is continuous at $\lambda_{\mathrm{c}}$. The resulting jump condition can be expressed as
\begin{equation}\label{eq:jump_condition}
 D_{\mathrm{I}} \partial_\lambda h_{\mathrm{I}}
 +
 D_{\mathrm{II}} \partial_\lambda h_{\mathrm{II}}
 =
 D_{\mathrm{III}} \partial_\lambda h_{\mathrm{III}},
\end{equation}
where all quantities in \eq{eq:jump_condition} are evaluated at $\lambda_{\mathrm{c}}$.

It is pedagogical to show how equation \eq{eq:DKE-w} is integrated, starting from the bottom of the wells towards smaller values of $\lambda$ and crossing $\lambda_{\mathrm{c}}$. Using regularity at the bottom of wells~I and~II, integration of \eq{eq:DKE-w} gives, for $\lambda > \lambda_{\mathrm{c}}$,
\begin{equation}
D_{\mathrm{I}} \,\partial_\lambda h_{\mathrm{I}} = \int_{B_{\min,\mathrm{I}}^{-1}}^{\lambda} \partial_\alpha J_{\mathrm{I}}\,\mathrm{d}\lambda'
\end{equation}
and  
\begin{equation}
D_{\mathrm{II}} \,\partial_\lambda h_{\mathrm{II}} = \int_{B_{\min,\mathrm{II}}^{-1}}^{\lambda} \partial_\alpha J_{\mathrm{II}}\,\mathrm{d}\lambda'.
\end{equation}
For $w=\mathrm{III}$, we integrate \eq{eq:DKE-w} starting at
$\lambda=\lambda_{\mathrm{c}}$. Employing the jump condition \eq{eq:jump_condition} relating
$\partial_\lambda h_{\mathrm{I}}$, $\partial_\lambda h_{\mathrm{II}}$ and
$\partial_\lambda h_{\mathrm{III}}$ at $\lambda_{\mathrm{c}}$,
we can write, for $\lambda<\lambda_{\mathrm{c}}$,
\begin{equation}
  D_{\mathrm{III}}\,\partial_\lambda h_{\mathrm{III}}
  = \int_{\lambda_{\mathrm{c}}}^{\lambda}
    \partial_\alpha J_{\mathrm{III}} \mathrm{d}\lambda'
    +
    \int_{B_{\min,\mathrm{I}}^{-1}}^{\lambda_{\mathrm{c}}}
    \partial_\alpha J_{\mathrm{I}} \mathrm{d}\lambda'
    +
    \int_{B_{\min,\mathrm{II}}^{-1}}^{\lambda_{\mathrm{c}}}
    \partial_\alpha J_{\mathrm{II}} \mathrm{d}\lambda'
    ,
  \label{eq:DIII-alpha-g-aux}
\end{equation}
which is nicely expressed in terms of $\widehat{J}$; that is,
\begin{equation}
  D_{\mathrm{III}}\,\partial_\lambda h_{\mathrm{III}}
  = \int_{\max\{B_{\min,\mathrm{I}}^{-1},
               B_{\min,\mathrm{II}}^{-1}\}}^{\lambda}
    \partial_\alpha \widehat{J}\,\mathrm{d}\lambda'.
  \label{eq:DIII-alpha-g-final}
\end{equation}
The remaining integration constants can be employed to
make $h$ continuous at junctures and to impose that $h$ vanish at the boundary between trapped and passing particles, i.e. $h(\lambda = B_M^{-1})=0$.

From equation \eq{eq:Q-general}, it is clear that omnigenous fields give zero $1/\nu$ transport because, by definition of omnigenity, $\partial_\alpha J = 0$ over the whole flux surface and the right-hand side of \eq{eq:Q-general} vanishes. Although less obviously, piecewise omnigenous fields also give zero $1/\nu$ transport. In piecewise omnigenous fields, $\partial_\alpha J = 0$ away from junctures, so only junctures could potentially contribute to the right-hand side of \eq{eq:Q-general}. Using continuity of $h$ and $\widehat{J}$ across junctures, and condition \eq{eq:jump_condition} at every juncture, one can integrate $h$ for piecewise omnigenous fields and show that  it vanishes (like in the case of omnigenous stellarators), and therefore that the right-hand side of \eq{eq:Q-general} vanishes.


\section{Solution to \eq{eq:def_Fs} in a prototypical piecewise omnigenous field}
\label{sec:calculation_F}

In Boozer coordinates, equation \eq{eq:def_Fs} reads
\begin{equation}\label{eq:eq_F_Boozer_coor}
\partial_\zeta F + \iota \partial_\theta F =  \left(I_t \partial_\zeta - I_p \partial_\theta\right)\frac{v_{||}}{\Omega} \frac{\Upsilon}{\Psi'_t} f_M.
\end{equation}
Let us streamline the calculation of $F$ in the piecewise omnigenous field of figure \ref{fig:prototypical_pwO_field}. For passing particles, a detailed computation of $F$ is provided in the appendix of \cite{Calvo2025}. The result is
\begin{equation}\label{eq:F_pwO_passing}
F =
 \left(
 \frac{v_{||}}{\Omega}\Big\vert_M - \frac{v_{||}}{\Omega}\Big\vert_m
 \right)
  \frac{I_t \Upsilon}{\Psi'_t} f_{M}
  \sum_{i} k_i \chi_i
  , \quad \mbox{$0 \le \lambda < B_M^{-1}$},
\end{equation}
where the notation employed write the right-hand side of \eq{eq:F_pwO_passing} is introduced in subsection \ref{sec:solution_DKE_banana_regime}. Next, we consider trapped particles. Let us assume that the particle is trapped in a well bounded by sides of type $i$ and rewrite \eq{eq:eq_F_Boozer_coor} in coordinates $\alpha = \theta - \iota \zeta$ and $y = \theta - a_i\zeta$. We have
\begin{equation}\label{eq:eq_F_alpha_y}
\partial_y F = - \left[
(\iota I_t + I_p) \partial_\alpha
+
(a_i I_t + I_p) \partial_y
\right]\frac{v_{||}}{\Omega} \frac{\Upsilon}{\Psi'_t (\iota - a_i)} f_M.
\end{equation}
Using that $\partial_\alpha (v_{||}/\Omega) = 0$, integrating in $y$, recalling that in the trapping well $B = B_m$ and choosing the integration constant so that $F$ is continuous at $\lambda = B_M^{-1}$, we obtain, for particles trapped in a well bounded by sides of type $i$,
\begin{equation}\label{eq:eq_F_trapped_i}
 F = - \frac{k_i I_t \Upsilon}{\Psi'_t}  \frac{v_{||}}{\Omega}\Big\vert_m f_M.
\end{equation}
Therefore, a compact expression for $F$ for trapped particles is given by
\begin{equation}\label{eq:eq_F_trapped}
 F = - \frac{I_t \Upsilon}{\Psi'_t}  \frac{v_{||}}{\Omega}\Big\vert_m f_M \sum_i k_i\chi_i , \quad \mbox{$B_M^{-1} \le \lambda \le  B_m^{-1}$}
 .
\end{equation}
Combining \eq{eq:F_pwO_passing} and \eq{eq:eq_F_trapped} we obtain the expression given in \eq{eq:F_pwO}.

Note that the expression for $F$ for trapped particles given in \cite{Calvo2025}, although sufficiently accurate for the arguments employed in that reference, has a discontinuity at the bottom of the trapping well that is not appropriate for the calculations of this paper.

\section*{References}


\begin{thebibliography}{10}
\expandafter\ifx\csname url\endcsname\relax
  \def\url#1{{\tt #1}}\fi
\expandafter\ifx\csname urlprefix\endcsname\relax\def\urlprefix{URL }\fi
\providecommand{\eprint}[2][]{\url{#2}}

\bibitem{Helander2014}
Helander P 2014 {\em Reports on Progress in Physics\/} {\bf 77} 087001

\bibitem{Kovrizhnykh1984}
Kovrizhnykh L 1984 {\em Nuclear Fusion\/} {\bf 24} 851

\bibitem{Calvo_2017}
Calvo I, Parra F~I, Velasco J~L and Alonso J~A 2017 {\em Plasma Physics and
  Controlled Fusion\/} {\bf 59} 055014

\bibitem{Beidler2021}
Beidler C~D, Smith H~M, Alonso A, Andreeva T, Baldzuhn J, Beurskens M~N~A,
  Borchardt M, Bozhenkov S~A, Brunner K~J, Damm H, Drevlak M, Ford O~P, Fuchert
  G, Geiger J, Helander P, Hergenhahn U, Hirsch M, H\"{o}fel U, Kazakov Y~O,
  Kleiber R, Krychowiak M, Kwak S, Langenberg A, Laqua H~P, Neuner U, Pablant
  N~A, Pasch E, Pavone A, Pedersen T~S, Rahbarnia K, Schilling J, Scott E~R,
  Stange T, Svensson J, Thomsen H, Turkin Y, Warmer F, Wolf R~C, Zhang D,
  Abramovic I, \"{A}k\"{a}slompolo S, Alcus\'on J, Aleynikov P, Aleynikova K,
  Ali A, Alonso A, Anda G, Ascasibar E, B\"{a}hner J~P, Baek S~G, Balden M,
  Banduch M, Barbui T, Behr W, Benndorf A, Biedermann C, Biel W, Blackwell B,
  Blanco E, Blatzheim M, Ballinger S, Bluhm T, B\"{o}ckenhoff D, B\"{o}swirth
  B, B\"{o}ttger L~G, Borsuk V, Boscary J, Bosch H~S, Brakel R, Brand H, Brandt
  C, Br\"{a}uer T, Braune H, Brezinsek S, Brunner K~J, Burhenn R, Bussiahn R,
  Buttensch\"{o}n B, Bykov V, Cai J, Calvo I, Cannas B, Cappa A, Carls A,
  Carraro L, Carvalho B, Castejon F, Charl A, Chaudhary N, Chauvin D,
  Chernyshev F, Cianciosa M, Citarella R, Claps G, Coenen J, Cole M, Cole M~J,
  Cordella F, Cseh G, Czarnecka A, Czerski K, Czerwinski M, Czymek G, da~Molin
  A, da~Silva A, de~la Pena A, Degenkolbe S, Dhard C~P, Dibon M, Dinklage A,
  Dittmar T, Drewelow P, Drews P, Durodie F, Edlund E, Effenberg F, Ehrke G,
  Elgeti S, Endler M, Ennis D, Esteban H, Estrada T, Fellinger J, Feng Y, Flom
  E, Fernandes H, Fietz W~H, Figacz W, Fontdecaba J, Fornal T, Frerichs H,
  Freund A, Funaba T, Galkowski A, Gantenbein G, Gao Y, García~Regaña J, Gates
  D, Geiger B, Giannella V, Gogoleva A, Goncalves B, Goriaev A, Gradic D, Grahl
  M, Green J, Greuner H, Grosman A, Grote H, Gruca M, Grulke O, Guerard C,
  Hacker P, Han X, Harris J~H, Hartmann D, Hathiramani D, Hein B, Heinemann B,
  Helander P, Henneberg S, Henkel M, Hergenhahn U, Hernandez~Sanchez J, Hidalgo
  C, Hollfeld K~P, H\"{o}lting A, H\"{o}schen D, Houry M, Howard J, Huang X,
  Huang Z, Hubeny M, Huber M, Hunger H, Ida K, Ilkei T, Illy S, Israeli B,
  Jablonski S, Jakubowski M, Jelonnek J, Jenzsch H, Jesche T, Jia M, Junghanns
  P, Kacmarczyk J, Kallmeyer J~P, Kamionka U, Kasahara H, Kasparek W, Kenmochi
  N, Killer C, Kirschner A, Klinger T, Knauer J, Knaup M, Knieps A, Kobarg T,
  Kocsis G, K\"{o}chl F, Kolesnichenko Y, K\"{o}nies A, K\"{o}nig R, Kornejew
  P, Koschinsky J~P, K\"{o}ster F, Kr\"{a}mer M, Krampitz R, Kr\"{a}mer-Flecken
  A, Krawczyk N, Kremeyer T, Krom J, Ksiazek I, Kubkowska M, K\"{u}hner G,
  Kurki-Suonio T, Kurz P~A, Landreman M, Lang P, Lang R, Langish S, Laqua H,
  Laube R, Lazerson S, Lechte C, Lennartz M, Leonhardt W, Li C, Li C, Li Y,
  Liang Y, Linsmeier C, Liu S, Lobsien J~F, Loesser D, Loizu~Cisquella J, Lore
  J, Lorenz A, Losert M, L\"{u}cke A, Lumsdaine A, Lutsenko V, Maassberg H,
  Marchuk O, Matthew J~H, Marsen S, Marushchenko M, Masuzaki S, Maurer D, Mayer
  M, McCarthy K, McNeely P, Meier A, Mellein D, Mendelevitch B, Mertens P,
  Mikkelsen D, Mishchenko A, Missal B, Mittelstaedt J, Mizuuchi T, Mollen A,
  Moncada V, M\"{o}nnich T, Morisaki T, Moseev D, Murakami S, Náfrádi G, Nagel
  M, Naujoks D, Neilson H, Neu R, Neubauer O, Ngo T, Nicolai D, Nielsen S~K,
  Niemann H, Nishizawa T, Nocentini R, N\"{u}hrenberg C, N\"{u}hrenberg J,
  Obermayer S, Offermanns G, Ogawa K, \"{O}lmanns J, Ongena J, Oosterbeek J~W,
  Orozco G, Otte M, Pacios~Rodriguez L, Panadero N, Panadero~Alvarez N,
  Papenfuß D, Paqay S, Pawelec E, Pedersen T~S, Pelka G, Perseo V, Peterson B,
  Pilopp D, Pingel S, Pisano F, Plaum B, Plunk G, P\"{o}l\"{o}skei P, Porkolab
  M, Proll J, Puiatti M~E, Puig~Sitjes A, Purps F, Rack M, Récsei S, Reiman A,
  Reimold F, Reiter D, Remppel F, Renard S, Riedl R, Riemann J, Risse K, Rohde
  V, R\"{o}hlinger H, Romé M, Rondeshagen D, Rong P, Roth B, Rudischhauser L,
  Rummel K, Rummel T, Runov A, Rust N, Ryc L, Ryosuke S, Sakamoto R, Salewski
  M, Samartsev A, Sánchez E, Sano F, Satake S, Schacht J, Satheeswaran G,
  Schauer F, Scherer T, Schlaich A, Schlisio G, Schluck F, Schl\"{u}ter K~H,
  Schmitt J, Schmitz H, Schmitz O, Schmuck S, Schneider M, Schneider W, Scholz
  P, Schrittwieser R, Schr\"{o}der M, Schr\"{o}der T, Schroeder R, Schumacher
  H, Schweer B, Sereda S, Shanahan B, Sibilia M, Sinha P, Sipli\"{a} S, Slaby
  C, Sleczka M, Spiess W, Spong D~A, Spring A, Stadler R, Stejner M, Stephey L,
  Stridde U, Suzuki C, Szab\'o V, Szabolics T, Szepesi T, Sz\"{o}kefalvi-Nagy
  Z, Tamura N, Tancetti A, Terry J, Thomas J, Thumm M, Travere J~M, Traverso P,
  Tretter J, Trimino~Mora H, Tsuchiya H, Tsujimura T, Tulip\'an S, Unterberg B,
  Vakulchyk I, Valet S, Van\'o L, van Eeten P, van Milligen B, van Vuuren A~J,
  Vela L, Velasco J~L, Vergote M, Vervier M, Vianello N, Viebke H, Vilbrandt R,
  von Stechow A, Vork\"{o}per A, Wadle S, Wagner F, Wang E, Wang N, Wang Z,
  Wauters T, Wegener L, Weggen J, Wegner T, Wei Y, Weir G, Wendorf J, Wenzel U,
  Werner A, White A, Wiegel B, Wilde F, Windisch T, Winkler M, Winter A,
  Winters V, Wolf S, Wolf R~C, Wright A, Wurden G, Xanthopoulos P, Yamada H,
  Yamada I, Yasuhara R, Yokoyama M, Zanini M, Zarnstorff M, Zeitler A, Zhang H,
  Zhu J, Zilker M, Zocco A, Zoletnik S and Zuin M 2021 {\em Nature\/} {\bf 596}
  221

\bibitem{Beurskens_2021}
Beurskens M, Bozhenkov S, Ford O, Xanthopoulos P, Zocco A, Turkin Y, Alonso A,
  Beidler C, Calvo I, Carralero D, Estrada T, Fuchert G, Grulke O, Hirsch M,
  Ida K, Jakubowski M, Killer C, Krychowiak M, Kwak S, Lazerson S, Langenberg
  A, Lunsford R, Pablant N, Pasch E, Pavone A, Reimold F, Romba T, von Stechow
  A, Smith H, Windisch T, Yoshinuma M, Zhang D, Wolf R and {the W7-X Team} 2021
  {\em Nuclear Fusion\/} {\bf 61} 116072

\bibitem{Carralero2022}
Carralero D, Estrada T, Maragkoudakis E, Windisch T, Alonso J~A, Velasco J~L,
  Ford O, Jakubowski M, Lazerson S, Beurskens M, Bozhenkov S, Calvo I, Damm H,
  Fuchert G, García-Regaña J~M, H\"{o}fel U, Marushchenko N, Pablant N, Sánchez
  E, Smith H~M, Pasch E and Stange T~a 2022 {\em Plasma Physics and Controlled
  Fusion\/} {\bf 64} 044006

\bibitem{Bozhenkov2026}
Bozhenkov S~A, Ford O, Wappl M, Bannmann S, Romba T, Perseo V, Aleynikova K,
  Zhang D, Amri I, Baehner J~P, Baldzuhn J, Baylor L, Boumendjel Y, Brandt C,
  Brunner J, Bueschel C, Carralero D, Dinklage A, Estrada T, Fuchert G, Gao Y,
  Geiger J, Gonda T, Gradic D, Hammond K, Hartmann D, Hirsch M, Jakubowski M,
  Knauer J, Knieps A, Kriete M, Krychowiak M, Langenberg A, Laqua H,
  Lopez~Cansino R, Louwe J, Maragkoudakis M, McNeely P, Mohammed A~I, Moseev D,
  Naujoks D, Pablant N, Panadero~Alvarez N, Pasch E, Poloskei P, Proll J,
  Rahbarnia K, Reimold F, Rust N, Schmidt G, Siddiki F~B~T, Smith H, Stange T,
  Tamura N, Thomsen H, Tsikouras A, Vecsei M, Viezzer E, Villalobos~Granados E,
  von Stechow A, Wagner J, Xanthopoulos P, Zanini M and Wolf R~a 2026 {\em
  Plasma Physics and Controlled Fusion\/} {\bf 68} 055015

\bibitem{Velasco2021b}
Velasco J, Calvo I, Mulas S, Sánchez E, Parra F, Cappa Á and the W7-X~Team 2021
  {\em Nuclear Fusion\/} {\bf 61} 116059

\bibitem{Sanchez2023}
S\'anchez E, Velasco J~L, Calvo I and Mulas S 2023 {\em Nuclear Fusion\/} {\bf
  63} 066037

\bibitem{Sanchez2026}
Sánchez E, Velasco J, Calvo I, García-Regaña J, Salcuni C and Alonso J 2026
  {\em Nuclear Fusion\/} {\bf 66} 056008

\bibitem{Goodman2024}
Goodman A~G, Xanthopoulos P, Plunk G~G, Smith H, N\"{u}hrenberg C, Beidler C~D,
  Henneberg S~A, Roberg-Clark G, Drevlak M and Helander P 2024 {\em PRX
  Energy\/} {\bf 3}

\bibitem{Goodman2025}
Goodman A~G, Plunk G~G, Xanthopoulos P, Drevlak M, Geiger J, Davies R, Smith
  H~M, N\"{u}hrenberg C, Beidler C~D, Henneberg S~A and Helander P 2025 {\em
  Journal of Plasma Physics\/} {\bf 91}

\bibitem{Hegna2025}
Hegna C, Anderson D, Andrew E, Ayilaran A, Bader A, Bohm T, Mata K~C, Canik J,
  Carbajal L, Cerfon A, Clark D, Cooper W, Davila N, Dorland W, Duff J, Goh B,
  Guttenfelder W, Holland C, Huet D, Kessing J, Knilans M, Landreman M, Lau C,
  Le~Bars G, Malkus A, Mandell N, Medasani B, Moreno C, Morrissey J, Pedersen
  T, Pflug E, Ramirez S, Smandych J, Schmitt J, Sinha P, Singh L, Suzuki Y,
  Tillack M, Rodriguez J~V, Willis K and Wilson P 2025 {\em Journal of Plasma
  Physics\/} {\bf 91}

\bibitem{Lion2025}
Lion J, Angl\`es J~C, Bonauer L, Ba\~n\'on Navarro A, Cadena~Ceron S, Davies R,
  Drevlak M, Foppiani N, Geiger J, Goodman A, Guo W, Guiraud E, Hernández F,
  Henneberg S, Herrero R, Hintze C, H\"{o}chter H, Jelonnek J, Jenko F, Jorge
  R, Kaiser M, Kubie M, Lascas~Neto E, Laqua H, Leoni M, Lobsien J, Maurin V,
  Merlo A, Middleton-Gear D, Pascu M, Plunk G, Riva N, Savtchouk M, Sciortino
  F, Schilling J, Shimwell J, Di~Siena A, Slade R, Stange T, Todd T, Wegener L,
  Wilms F, Xanthopoulos P and Zheng M 2025 {\em Fusion Engineering and
  Design\/} {\bf 214} 114868

\bibitem{Swanson_2026}
Swanson C, Kumar S, Dudt D, Flom E, Kalb W, Kruger T, Martin M, Olatunji J,
  Pasmann S, Tang L, {von der Linden} J, Wasserman J, Avida M, Basurto A,
  Dickerson M, {de Boer} N, Donovan M, {Doudna Cate} A, Fort D, Harris W, Khera
  U, Koen A, Labbate J, Maitra N, Ottaviano A, Parmar R, Paul E, Reydel B, {van
  Riel} A, Romano P, Savastianov M, Saxena S, Seethalla S, Srinivasan S, Wu R,
  Nash D, Priebe J, Slepchenkov M, Walsh S, Berzin B and Gates D 2026 {\em
  Fusion Engineering and Design\/} {\bf 232} 115999

\bibitem{Lazerson_2026_arXiv}
Lazerson S~A, Coelho A~J, Douqa D, Fessler A~A, Hübner L, Moscheni M, Hodge E,
  Kembleton R, Sissonen J, Särkimäki K, Snicker A and the Gauss Fusion~Team
  2026 {The fixed boundary plasma equilibrium basis for a one Gigawatt electric
  stellarator power plant} \urlprefix\url{https://arxiv.org/abs/2607.09346}

\bibitem{Cary1997}
Cary J~R and Shasharina S~G 1997 {\em Physical Review Letters\/} {\bf 78} 674

\bibitem{Parra2015}
Parra F~I, Calvo I, Helander P and Landreman M 2015 {\em Nuclear Fusion\/} {\bf
  55} 033005

\bibitem{Helander2009}
Helander P and N\"uhrenberg J 2009 {\em Plasma Physics and Controlled Fusion\/}
  {\bf 51} 055004 ISSN 1361-6587
  \urlprefix\url{http://dx.doi.org/10.1088/0741-3335/51/5/055004}

\bibitem{Grieger_fst_1992}
Grieger G, Beidler C, Harmeyer E, Lotz W, Ki{\ss}Linger J, Merkel P,
  N\"{u}hrenberg J, Rau F, Strumberger E and Wobig H 1992 {\em Fusion
  Technology\/} {\bf 21} 1767--1778

\bibitem{Velasco2024}
Velasco J~L, Calvo I, Escoto F~J, S\'anchez E, Thienpondt H and Parra F~I 2024
  {\em Physical Review Letters\/} {\bf 133}

\bibitem{Velasco2025}
Velasco J, S\'anchez E and Calvo I 2025 {\em Nuclear Fusion\/} {\bf 65} 056012

\bibitem{Calvo2025}
Calvo I, Velasco J~L, Helander P and Parra F~I 2025 {\em Physical Review E\/}
  {\bf 112}

\bibitem{Fernandez-Pacheco2026}
Fernández-Pacheco V, Velasco J, Sánchez E, García-Regaña J, Alonso J, Calvo I,
  Carralero D and Gaur R 2026 {\em Physical Review X\/}

\bibitem{Liu_arXiv}
Liu H, Yu G, Zhu C, Velasco J~L, Gaur R, Panici D, Kolemen E, Yu M, Ding W,
  Wang S and Zhuang G 2025 Optimizing stellarators with hidden symmetry
  \urlprefix\url{https://arxiv.org/abs/2502.09350}

\bibitem{Liu2026}
Liu H, Yu G, Luis~Velasco J and Zhu C 2026 {\em Nuclear Fusion\/} {\bf 66}
  086043

\bibitem{Velasco2026}
Velasco J, Calvo I, Fernández-Pacheco V, Liu H, Padidar M, Sánchez E, Yu G and
  Zhu C 2026 {\em Nuclear Fusion\/} {\bf 66} 094002

\bibitem{Velasco_arXivb}
Velasco J~L, Calvo I and García-Regaña J~M 2026 Control of the bootstrap
  current in approximately quasi-axisymmetric magnetic fields
  \urlprefix\url{https://arxiv.org/abs/2603.20125}

\bibitem{Landreman2012}
Landreman M and Catto P~J 2012 {\em Physics of Plasmas\/} {\bf 19} 056103

\bibitem{Hazeltine_1973}
Hazeltine R~D, Hinton F~L and Rosenbluth M~N 1973 {\em The Physics of Fluids\/}
  {\bf 16} 1645

\bibitem{Boozer1981}
Boozer A~H 1981 {\em The Physics of Fluids\/} {\bf 24} 1999

\bibitem{Rosenbluth1972}
Rosenbluth M~N, Hazeltine R~D and Hinton F~L 1972 {\em The Physics of Fluids\/}
  {\bf 15} 116

\bibitem{Herbemont_2022}
d'Herbemont V, Parra F~I, Calvo I and Velasco J~L 2022 {\em Journal of Plasma
  Physics\/} {\bf 88} 905880507

\bibitem{Beidler2011}
Beidler C~D, Allmaier K, Isaev M~Y, Kasilov S~V, Kernbichler W, Leitold G~O,
  Maassberg H, Mikkelsen D~R, Murakami S, Schmidt M, Spong D~A, Tribaldos V and
  Wakasa A 2011 {\em Nuclear Fusion\/} {\bf 51} 076001

\bibitem{Escoto2024}
Escoto F~J, Velasco J~L, Calvo I, Landreman M and Parra F~I 2024 {\em Nuclear
  Fusion\/} {\bf 64} 076030

\bibitem{Calvo2018}
Calvo I, Velasco J~L, Parra F~I, Alonso J~A and García-Regaña J~M 2018 {\em
  Journal of Plasma Physics\/} {\bf 84}

\bibitem{Connor1973}
Connor J and Hastie R 1973 {\em Nuclear Fusion\/} {\bf 13} 221

\end{thebibliography}

\providecommand{\noopsort}[1]{}\providecommand{\singleletter}[1]{#1}%
\providecommand{\newblock}{}

\end{document}